\documentclass[11pt,a4paper]{article} 
\usepackage{hyperref,url,graphicx}
\usepackage[round]{natbib}
\usepackage{enumitem}
\usepackage{setspace,color}%
\usepackage{amsmath}
\usepackage{amssymb}

\onecolumn 
\usepackage{hyperref,url,graphicx}
\defcitealias{fsrdeo26}{FSR, 2026}
\defcitealias{primer}{RS/RSE, 2020}
\defcitealias{ICCA}{ICCA, 2019}
\defcitealias{swgdam}{SWGDAM, 2025}
\defcitealias{RCPCH}{RCPCH, 2016}

\usepackage{subfigure}

\graphicspath{{Fig/}}

\begin{document} 

\title{Proper probabilistic reasoning is necessary for justice: rethinking the Lucy Letby case}
\author{Dr Amy L Wilson,\\ School of Mathematics and Maxwell Institute for Mathematical Sciences,\\  University of Edinburgh\\
Professor Jim Q Smith,\\ Department of Statistics, University of Warwick}
 \date{Corresponding author: Amy.L.Wilson@ed.ac.uk}

\date{}

\maketitle





\abstract{In 2023 a neonatal nurse, Lucy Letby, was convicted of seven counts of murder and seven counts of attempted murder. Since her conviction many experts have disputed the evidence presented at her trial. Complex criminal cases like the Letby case require jurors and judges to make decisions based on careful relative judgments about a priori very unlikely events. Such judgments are fraught with difficulty, and can be prone to error, due to intricate dependencies between different pieces of evidence and arguments in the case. 
This paper argues that Chain Event Graphs are a useful tool for supporting logical decision-making in criminal cases because they force explicit and transparent modelling of the evidence and arguments. We show that for the Letby case, a rational juror constructing a Chain Event Graph based on evidence presented at the original trial would likely have found Letby guilty, but that another juror, faced with new information that has emerged post-trial, would likely come to a very different view.}

\maketitle

\section{Introduction}

In August 2023, a neonatal nurse, Lucy Letby, was found guilty of seven counts of murder and seven of attempted murder. In July 2024 she was convicted on one further count of attempted murder. As of December 2026 she has failed to gain permission to appeal any of these convictions. The Lucy Letby case has ignited considerable controversy in the UK and internationally. After court reporting restrictions were lifted in July 2024, academics and other experts from multiple disciplines (including statistics, medicine, engineering, psychology, public health, and law) have argued that problems with the evidence presented in the trials render the convictions unsafe. The Criminal Cases Review Commission is currently reviewing her convictions. 

One criticism that has been made of the dissenting experts is that they are focused on one narrow area of evidence, and not on the case as a whole. In this paper, we argue that probabilistic reasoning is necessary to understand the implications of a combination of evidence, and that graphical modelling approaches are a useful tool for representing competing explanations and evidence in criminal cases. As reasoning in the criminal court is usually presented by barristers in terms of storylines through time, Chain Event Graphs (CEGs) that focus on evolving events through time are a natural choice of graphical model for this purpose. 

We present a CEG of the Letby case and use it to study both why the jurors might have returned the verdict that they did in the first trial, and why with the new evidence and information that has arisen post-trial, a new jury might now return a different verdict. 

We also argue that there were statistical deficiencies in the presentation of information on the death rate on the neonatal ward, and the association between Letby and the incidents that were said to be malicious harm. Where statistical information is presented in court, it is crucial that qualified statisticians are used, both to analyse the data and to ensure that any conclusions are properly interpreted by the jury.

\section{The Background to the Lucy Letby case}
\label{BG}

First we summarise some of the facts and hypotheses that are open to the public regarding the Letby case. As some of the discussion surrounding this case has been controversial, we focus on details we can be reasonably sure of and give references. These details are largely from newspaper reports and documents released as part of the subsequent public inquiry into events at the hospital \citep{thirlwall_inquiry}, because the evidence used in the case is not publicly available. Of course, newspaper reports may be incorrect, documents studied without context may be misinterpreted and important details may not have been made publicly available, so we cannot say with certainty that our models truly do represent the complete set of available knowledge at each stage of the case. However, we think that sufficient detail has been released to inform the
construction of a reasonably realistic model representing the case as it was presented, and how, given the new expert commentary and available evidence, the model could be updated to reflect the new information available.

A cluster of three deaths occurred on the level two neonatal unit (NNU)\footnote{A neonatal unit certified to admit babies of greater than 27 weeks gestational age} at the Countess of Chester hospital (CoCH) in June 2015. This cluster incident led to concern on the unit and the association of the three deaths with one particular nurse was noted \citep[p52]{thirlwall_opening}:
\begin{quote}
    `by 22 June [2015], the day of the third death, Dr Brearey had identified an unusual
increase in deaths on the unit and identified the need
for a review...Dr Brearey had also...observed that one nurse was, `present for all
three episodes' albeit noting that it, `was not the
nurse responsible for [Child D]' .
\end{quote}

As more deaths occurred over the next 13 months, the doctors became increasingly suspicious and continued to analyse which doctors and nurses had been on shift at the times of the deaths. A nurse was believed to have been present on the unit for most of the deaths. This nurse was Lucy Letby, and the association of her presence at the deaths ultimately led to suspicion being focused on her, e.g. see the red highlighting in \citep{thirlwall_INQ0003190}. At the time, there was very little evidence linking Letby to the deaths other than this statistical association, as shown by the Senior Management Statement to the Thirlwall Inquiry \citep{smtcoch}:
    \begin{quote}
        `The Consultants explained that their allegation was based on Letby being on shift 
on each occasion an infant died (although not necessarily caring for the infant)\footnote{Note that this point is incorrect as she was not on shift for every death, she was on shift for ten of the 13 deaths between June 2015 and June 2016} combined with a `gut feeling'. There was no other evidence to link Letby to the
deaths. '
    \end{quote}

One piece of evidence that did link Letby to the deaths was eyewitness evidence given by a consultant doctor (Dr Ravi Jayaram), who testified that he had seen Letby standing over the cot of a baby who was suffering a collapse without raising the alarm. Some months after the original trial, this testimony was discredited because emails emerged in which Jayaram described Letby calling him for assistance during this incident \citep{Unherd_Jayaram}. 

The consultants eventually persuaded the hospital senior management and the police to begin a forensic investigation into some of the deaths and collapses on the CoCH NNU unit, partly motivated by a report into the deaths by the Royal College of Paediatrics and Child Health (RCPCH) which recommended a forensic investigation \citepalias{RCPCH}. This report was not put before the jury in the original trial, despite being quite critical of the care provided by the CoCH NNU \citep{transcript_RCPCH}\footnote{Part of the reason for this was because the Judge argued that because the defence could not support arguments of increased risk of death in the RCPCH report with a statistical analysis, the RCPCH report could not be admitted as evidence. Despite this, the Crown Prosecutor was allowed to make many statistical claims that were unsupported by statistical analysis.}. As part of their investigation, the police employed a paediatrician (Dr Dewi Evans) as a medical expert, and tasked him with investigating the deaths that occurred between June 2015 and June 2016 as well as a set of `unexpected' collapses \citep{coall}. There was no objective definition of an unexpected collapse, creating a possible source of confirmation bias in that the very doctors that were suspicious of Letby may have been allowed to suggest which collapses the police should investigate. This makes the later implication that Letby was associated with more collapses than would be expected a problematically circular argument.

Dr Evans was initially given the medical records of 33 babies to assess, later looking at an additional 28 \citep{coall}. Many of the deaths and unexpected collapses that Dr Evans was given to assess had already been investigated during post mortems, internal reviews at the hospital and external reviews commissioned by the senior management team \citep{thirlwall_hawdon_mcp}. While these reviews concluded that some of the deaths were unexplained, others were said to be explained, unsatisfactory care was listed as a possible factor, and no-one purported that the deaths or collapses might have been caused by foul play or identified any possible mechanism for murder or attempted murder. In contrast to this uncertainty, after the trial Dr Evans gave an interview in the media in which he declared that it took him ten minutes to determine that one particular baby had been murdered \citep{private_eye_babyo}.

It is not clear why Dr Evans was given medical records to analyse in batches and what process was followed in determining which of the events he determined to be suspicious met the threshold for being included in the indictment. It later emerged that there was also some iteration in whether particular incidents were suspicious or not, and on the timing of these incidents \citep{unherd_changes}. For example, as described in \citep{unherd_changes}, for some of the babies analysed, Dr Evans initially identified certain times at which he thought foul play might have occurred, but these times were changed by the time of the final indictment. Letby had not been on shift during the initial times identified. As Dr Evans had access to at least some information on Letby's shifts, this alteration of timing could have been a result of inadvertent confirmation bias\footnote{E.g. he stated in an interview with the Telegraph that he was given unredacted medical records \citep{telegraph_unredacted}}. 

It is also not clear whether or not Letby was on shift for all of the events (either collapses or deaths) identified as suspicious by Evans. The only information that has been publicly released is whether she was on shift or not for the events that were identified as suspicious by Evans \textit{and} included on the indictment. While issues around the reliability of Dr Evans as an expert witness were raised at trial and in the Court of Appeal, we have not been able to find information on to what extent the issues around confirmation bias and the process by which the deaths and collapses were selected were raised. Letby's barrister did request further information, saying privately to the Judge: `we seek to know the extent to which Ms Letby is herself a factor in this scoring and the weight given to that to better be able to determine the extent to which some of these allegations merely
reflect her presence and that that has made all the difference, rather than the strength of the medical evidence as such.'. The Crown Prosecutor responded that there was no relevant material to disclose \citep{transcript_matrix}.

In analysing the deaths and unexpected collapses, Dr Evans hypothesised several different methods by which these infants had been assaulted and the Crown Prosecution Service decided there was sufficient evidence to bring a case against Letby. Dr Evans and other neonatal experts called by
the prosecution asserted that the causes of death and collapse hypothesised by Dr Evans were all plausible. No medical expert was called by the defence to give oral evidence against Dr Evans' assertions, although Dr Evans was cross-examined by the defence legal team regarding the causes of death. 

In August 2023, Letby was convicted of seven counts of murder and seven of attempted murder (the latter corresponding to six babies). In July 2024 she was convicted of another count of attempted murder, on which the jury had previously failed to reach a verdict. Letby has continually asserted her innocence. We develop two different and competing stories to explain the train of events on the CoCH NNU, which we will model using a Chain Event Graph. These are opposing arguments to be tested and we do not claim either is true. 

\subsection{Prosecution case}

Over about a year spanning June 2015 - June 2016 Lucy Letby started attempting to murder babies. This resulted in an increase in the number of deaths on the unit relative to the mean level in previous years. 

When records concerning the infants were examined by experts, 25 suspicious events were identified. Letby was the only nurse with access to all of these children, as shown by a duty roster table drawn up to indicate which staff were on shift at the key time associated with each suspicious incident. The medical evidence points incontrovertibly to the conclusion that all of the babies on the indictment were assaulted using a variety of
methods as asserted by Dr Evans and other medical experts. As Letby was the only nurse with access to all of the babies, these assaults must have been committed by her.

Letby wrote a confession note that was found at her home, and kept the medical handover notes of the babies she assaulted as trophies of her crimes. As she was fixated on the babies she had assaulted, she also searched for their families on social media.

\subsection{Defence case}

The probability of a nurse participating in the serial murder of babies is extremely small. In the unlikely case that there were a murderer on the unit, no-one saw Letby doing anything suspicious and so harm could well have been intentionally caused by others.

Between June 2015 and June 2016, the CoCH NNU was unhygienic, under-skilled and under-staffed. The babies admitted during this period were also sicker than usual. The increased death rate during this period can be entirely explained by these issues. 

The consultant doctors on the unit, who would otherwise be at least indirectly responsible for the increase in deaths, searched for an alternative explanation as they were unable to accept that the death rate may have been caused by unsatisfactory care. On noticing that Letby had been on shift for many of the deaths, they became convinced that she was responsible for these deaths and hence pressed the management of the hospital to pursue a forensic investigation. 

Letby was a dedicated nurse. She was one of the most highly qualified nurses within her pay band. She volunteered for extra shifts at the busiest times, and she took responsibility for looking after the sickest babies. These attributes mean that it was not surprising that she was on shift for more of the incidents identified by Dr Evans, especially when combined with the bias in the selection and analysis of these incidents. All of the evidence concerning the symptoms of
babies she was accused of harming could be simply explained by the fact that the babies were very sick and that the unit was under-skilled, under-staffed and unhygienic. 

\section{Chain event graphs for modelling evidence in court}

\subsection{Chain event graphs}

There are many different types of graphical model that can be used to depict the relationships between storylines presented in court and evidence. Three such methods that use natural language descriptions of storylines are compared in \citep{Knox}. Two of the methods -- Bayesian Networks (BNs) and Chain Event Graphs (CEGs) -- have the advantage that they can be used as an interface between natural language explanations and classes of probability model. This property has two useful consequences. Firstly, the logical laws of probability can be used to draw probabilistic conclusions from various premises, so that these premises can be explored and, if necessary, adapted. Secondly, statistical data from experimental studies can be embedded in a formal way so that inferences about the strength of evidence for and against competing propositions can be evaluated. 
These advantages have been demonstrated for BNs (see e.g. \citep{Knox, Aitken1989,dahlman2022causal} and references therein) and more recently for CEGs \citep{Compton}.

The elicitation of probabilistic graphical models typically takes place in two phases. In the first phase a graphical framework is elicited to knit together different facts, evidence and assertions into a composite picture describing the competing storylines. In the second phase, probabilities are assigned according to the mathematical structure of the particular approach chosen, and the graph is then used to explore the uncertainties associated with the case. 

Although BNs are useful for mapping dependence relationships between different components of a criminal case,  when events are primarily described in the form of stories through time, the CEG is proving to have distinct advantages. One major advantage is that a CEG provides a direct representation of how the events within each of the storylines might have unfolded. This makes the structure of the CEG easier to elicit and easier to understand. Another advantage is that, unlike the BN, the CEG can represent asymmetries whilst retaining the interpretability of the framework. There is an extensive literature describing how CEGs (and the equivalent family of staged trees) can be used generically to make inferences (e.g. \citep{SmithAnderson08}, \citep{Collazzobook}). In this paper we develop a CEG to support reasoning in the Lucy Letby case, and use this CEG as a framework for reanalysing the inferences made in the trial. We show how the CEG can be used to determine the effect that new information arising after the trial might have had on the jury.

A CEG is a simple adaptation of the well-known event tree. Event trees were central to many early frameworks for probabilistic decision analysis \citep{howard1966decision, smith1989, smithbook}. Their vertices represent a \emph{situation} of what might happen. The edges emanating from a vertex represent the things that could happen next. A \emph{leaf} vertex is a terminal outcome of the storyline (i.e. it has no emanating edges). A \emph{floret} is a sub-tree consisting of a non-leaf vertex as its root, its emanating edges, and the receiving vertices to these edges.

The root-to-leaf paths of an event tree depict different possible unfolding stories, making event trees well-suited for representing the possible stories or explanations being debated in a criminal trial. Furthermore, it is straightforward to embed an event tree in a family of probability models. The atoms of the probability space are the root-to-leaf paths, so the event tree annotates each atom or storyline by the sequence of edge features which would lead to it. Furthermore, if we were to embellish the event tree into a probability tree by annotating each of the edges of its florets by probabilities that sum to one, this would define a full probability model. It is easy to check that the atomic probabilities of this model are simply the products of the edge probabilities along its root-to-leaf paths.

One feature of the event tree is that its topology is simply a tree and so does not depict much intrinsic structure within the different unfolding stories it represents. By converting an event tree into a CEG we can embed various relevant statements into the graphical model, for example information about conditional dependence which might be implicit or explicit in statements made to the court. To convert an event tree into a CEG we first create a \emph{staged tree} by colouring the roots and the emanating directed edges of two florets when the, as yet unquantified, probabilities across the two different florets are equal. These two florets are said to be in the same \emph{stage}. Thus, when the owner of the CEG believes that two situations are in the same stage, this is equivalent to believing that the likelihood of what happened next would not depend on which of those two situations had occurred.

The staged tree can then be simplified into a CEG. This is done by merging any two subtrees together if they are totally coloured and the colourings are isomorphic across the two trees. Two such situations are said to be in the same \emph{position}.  The positions represent the intrinsic features of the different competing possible storylines in the case. For a legal CEG we amalgamate all leaf nodes that support the defence case into one sink vertex we label $\infty_{d}$ and all those supporting the prosecution case into another sink vertex $\infty_{p}$. Using this construction we can highlight which of the various stories support the defence version of events and which support the prosecution version. The edge probabilities along the paths in the CEG simply mirror those in the corresponding event tree. 

As for the event tree, the root-to-leaf paths explicitly depict the step-by-step unfoldings of one of the potential storylines of how things might have happened. The graph annotates each atom of the probability space by an explanatory storyline, and the probability associated with this storyline is the product of the edge probabilities along its path.

\subsection{Modelling legal arguments and evidence}

Juries or judges could use CEGs as decision-support tools. They represent mental maps of the storylines and evidence in a case but also respect probability theory, thus providing a logically consistent framework for assessing the relative probabilities of the different arguments being made. For straightforward cases, such tools are largely irrelevant, but for complex cases these tools can be very helpful in avoiding logical fallacies when interpreting evidence. A CEG used as part of a legal case is inherently subjective. Even where the topology of a CEG is uncontroversial, jurors must make their own assessments of the edge probabilities to arrive at their own verdict. However, it is nevertheless possible to use a CEG to benchmark and explore the reasoning that might have occurred in a case, and to assess whether a different conclusion might have been reached if evidence had been presented in a different way.

There are several ways in which the fundamental principles of probability incorporated within the CEG can aid in legal decision-making. Firstly, if a deliberator assigns a zero probability to one edge in an unfolding storyline then, because the
probability of that storyline is given by the product of its edge probabilities, the CEG will assign a probability of zero to the whole storyline, as is logically correct. All such paths can then be greyed out of the depiction, leaving only the remaining real
possibilities.

Secondly, in UK criminal trials, there are some facts which are agreed by all parties in the case, limiting the candidate stories. For example, in the Letby case no-one contested the compiled shift records or that medical notes for some of the babies were found at Letby's home. In cases with forensic evidence, the existence of and measurements associated with this forensic evidence might be uncontested (for example the measurements associated with a DNA trace). If all parties are in agreement, then the accepted rules of conditional probability are such that it is reasonable to assign zero probability to any version of the storyline which is not consistent with these facts, even when these facts
occurred after the events of the case took place. In the CEG
this means that we can erase all paths that lead to impossible atoms. The probabilities of the remaining storylines, posterior to these facts, can be calculated as before by multiplying together all their edge probabilities, but then rescaling these by dividing the totals by the sum of the probabilities, i.e. by conditioning on the event that subsequently all the agreed facts occurred. This means that the odds ratio over
all the remaining stories will be the same as it was before these facts had been learned, so the formal strength of
evidence for the defence propositions against the prosecution propositions can be calculated as
\begin{equation*}
\frac{p(\infty_{d})}{p(\infty_{p})}=\frac{\sum_{\gamma\in\Gamma_{d}}%
{\displaystyle\prod\limits_{e\in\gamma}}
p(e)}{\sum_{\gamma\in\Gamma p}%
{\displaystyle\prod\limits_{e\in\gamma}}
p(e)}.%
\end{equation*}

Here, $\Gamma_{d}$ ($\Gamma_{p}$) denotes the set of paths $\gamma$ ending in
the sink vertex $\infty_{d}$ ($\infty_{p}$) and $e\in\gamma$ denotes an edge
$e$ on the edge set $E(\mathcal{C})$ of the CEG\ whose graph is $\mathcal{C}$. Using this formula, the strength of evidence for and against the prosecution and defence case is given as a function of the edge probabilities $\left\{
p(e):e\in E(\mathcal{C})\right\}$. The owner of $\mathcal{C}$ can use this ratio of polynomials to investigate the impact of varying the edge probabilities. 

The graph of a legal CEG is thus usually drawn conditional on the agreed facts of the case, removing all root-to-leaf paths which are not consistent with these facts, i.e. including only paths in $\Gamma_{d}\cup\Gamma_{p}$ \citep{Compton}. This is a variation on the standard depiction of the CEG, used because, as above, in many legal cases we can rule out many of the events that might have happened. As for the odds ratio, the relative plausibility of each pair of storylines, expressed as the ratio of their atomic probabilities, stays the same as it was before these events were ruled out. In the CEG this means that we can retain the edge probabilities we might have used prior to learning this evidence, provided these edge probabilities are used to compare the likelihood of one collection of stories to another.

Further detailed discussion on the construction of a CEG are given in \citep{Collazzobook}, with the use of these methods for the analysis of serious criminal cases in \citep{Compton}.

\subsection{Graphs for representing judicial inferential reasoning}

Recent psychological experiments have shown that, when presented with information in a balanced and transparent way, and in circumstances where the appropriate underlying probability model of a case is fairly simple and uncontentious, jurors can make inferences roughly consistent with Bayesian reasoning \citep{Shengelia}. However, the application of technologies for eliciting subjective probabilities in domains outside the court have also taught us that non--specialists find this elicitation much easier if it is supported through graphical models, rather than by matching their inference to a corresponding probability model directly (see \citep{smithbook} and references therein). The BN or DAG is the most widely used framework to support this way of pre-processing domain knowledge, but CEGs have been increasingly used where they better represent the reasoning commonly used in that domain (see e.g. \citep{Bunnin2021, Shenvi2023, ramiah2026}). 

One challenge faced by jurors in complex criminal cases is that before the criminal act occurred, all possible versions of the storyline that might explain the criminal act can be very unlikely. Most people would contend that the probability that a nurse working at a neonatal unit would turn out to be a serial killer is extremely small \citep{Forrest}. For a rational juror\footnote{Defined as a juror who is trying to make sense of the evidence that is presented to them, and to weigh the relative strengths of the prosecution and defence arguments.} to nevertheless find Letby guilty of murder they must determine that all alternative possible explanations are even more unlikely. Faithfully balancing the relative probabilities of these a priori unlikely events is extremely hazardous to perform directly, even for professional statisticians. The CEG provides a systematic framework for deconstructing such probabilistic reasoning via the different stories underpinning the competing cases.

A second challenge facing jurors, barristers and judges alike is that they are often reliant on expert witness testimony concerning scientific evidence. In the case of Lucy Letby this largely centred around medical expert evidence. They therefore need to process sometimes conflicting assertions from witnesses of varying credibility to arrive at their own personal judgments about the strength of evidence supporting the different but unlikely explanations. Again, the CEG enables the logical processing of subjective judgments about these assertions. 

In complex cases, trying to reason without a systematic framework like a CEG to ensure the correct application of the laws of probability can lead to errors and miscarriages of justice. For example, a common logical error is to mistake a small probability of some observed medical evidence under a proposition of death by natural causes with a small probability of death by natural causes \citep{Hill}\footnote{This is known as the Prosecutor's Fallacy}. Guidance and training are needed for the lawyers who are responsible for weaving expert testimony into a convincing narrative for the judge and jury to prevent errors like this. 

In forensic science, much research has been done to support the interpretation and communication of evidence in criminal cases. This work is now being developed as guidance and gradually applied by forensic scientists in UK courts \citepalias{fsrdeo26, primer, ICCA}, but it is not clear to what extent this guidance is used for evidence types not included within the traditional forensic sciences \citep{bmj, Munro25}. Furthermore, while BNs and CEGs have been proposed in academic studies for modelling multiple pieces of dependent evidence and testimony, they are rarely used in practice, and there has even been public opposition to experts using probabilistic methods for modelling possible activities in criminal cases \citepalias{swgdam}. We believe: 1) there is no logical alternative to a probability model, 2) such models must be explicit and transparent, and 3) CEGs (and other graphical models) are a key tool in enabling structured and transparent probabilistic reasoning. 




In our view, the natural framework around which to build a probability model of a complex criminal case is a CEG. In the next section, we develop a CEG for the Letby case to use as a normative framework for understanding how different approaches to communicating evidence might have influenced the decisions made by the jurors, and how these decisions might be influenced by information released subsequent to the trial. The Letby case was extremely complex and as such we cannot fully incorporate all of the facts, evidence and arguments in our CEG. We have focused on the evidence that we believe to be central, and that can be explored in the open domain. Although we in no way see the analysis below as definitive, we have tried to be as faithful as we can to the evidence that is currently available.

\section{A Chain Event Graph of the Lucy Letby Case}

We simplify our CEG by
representing only storylines associated with the defence case that Letby was \emph{innocent of all charges}, versus prosecution storylines that she \emph{murdered or attempted to murder all 13 babies (14 events)} that she was ultimately convicted of murdering or attempting to murder in her first trial. Letby was not convicted of all the counts of attempted murder that she was charged with, but including all possible permutations of the various charges would lead to a very large graph. However, it would be relatively straightforward to include storylines associated with Letby harming specific subsets of babies by adding the corresponding root-to-leaf paths to the topology of the simpler graph.

\subsection{Key propositions}

\begin{figure}
    \centering
    \includegraphics[ width=\linewidth, trim={1cm, 9.5cm, 2.5cm, 4cm}, clip]{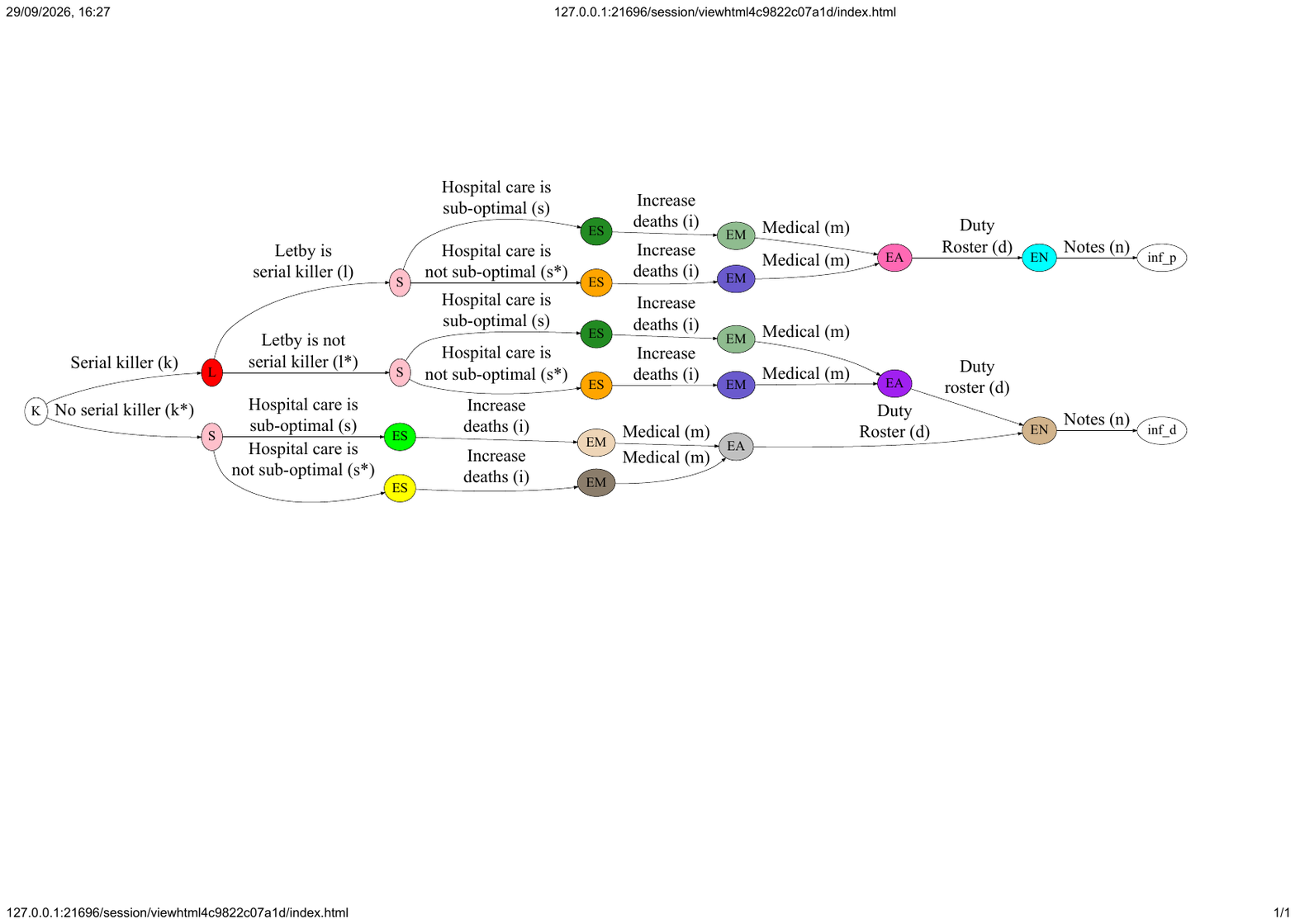}
    \caption{Chain Event Graph for the broad arguments and groups of evidence in the Letby case. Vertices are shown as circles with edges as arrows.}
    \label{CEG}
\end{figure}

The initial vertices of a CEG normally
introduce the central issues first, although this is not necessary. In a legal context these might correspond to the ultimate defence or prosecution propositions associated with the evidence being considered \citep{COOK1998231}. The CEG we draw for the Letby case (Figure \ref{CEG}) aims to support judicial reasoning and so the initial vertices model the central issue of whether or not there was a serial killer in the unit at all during the period in question and, if so, whether this killer was Lucy Letby. In forensic science, this would be termed an offence level proposition. These initial vertices are shown in Figure \ref{CEG}, as the root situation $K$ with emanating edges representing whether there was a serial killer on the unit ($k$) or not ($k*$), followed by the variable $L$, modelling whether the killer was Letby ($l$), or someone else ($l*$). Obviously, the vertex $L$ only appears on the paths beginning with the edge $k$.

One key argument made at trial by the defence was that the neonatal unit was at that time experiencing a period of sub-standard care provision ($s$) \citep[p11]{transcript_Defence_closing}. This was disputed at trial by doctors at the CoCH, who asserted that it was safe ($s^*$). As described in Section \ref{BG}, it emerged post-trial that the hospital care had been criticised by the Royal College of Paediatrics and Child Health (RCPCH) \citepalias{RCPCH}, but that this report had not been put before the jury. This issue of sub-standard care applies whether or not there was a murderer on the unit. 

In Figure \ref{CEG} we model the uncertainty associated with the standard of care at the hospital using the emanating edges of vertices labelled $S$. Let the receiving situations of combinations of $\{k,k^*\}$ and $\{l, l^*\}$ \ be denoted $\{S(k, l),S(k, l^*), S(k^*)\}$, each having emanating edges labelled $\{s,s^*\}$ (substandard or safe, respectively). A reasonable assumption might be that safety (measured in terms of features like the cleanliness of the unit, the competence of the doctors, staffing levels, and appropriate management policies) does not depend on whether or not a serial killer was present, or on who that serial killer was. With this assumption,  $S(k, l)$, $S(k, l^*)$, and $S(k^*)$ are in the same stage, and thus the vertices labelled $S$ are all coloured pink, to indicate that the pairs of emanating edges have the same probabilities. 

\subsection{Factual evidence}

Following the propositions associated with the initial vertices, the remaining vertices and edges in Figure \ref{CEG} are associated with the key categories of factual evidence presented in court. The existence of this evidence is undisputed, but the probabilities associated with it were contested. These categories of evidence are:
\begin{enumerate}
\item The increase in the number of deaths $ES=i$ on the CoCH NNU between June 2015 and June 2016 inclusive that led to the hospital contacting the police to begin an investigation into Letby. 
\item The extensive medical evidence $EM=m$ presented to the court. This evidence consisted of expert testimony from a number of different medical experts on the cause and timing of the murder or attempted murder of the babies, as well as medical records, and other medical information, e.g. x-rays, blood tests, and scans.
\item Evidence associated with Letby's presence on the CoCH NNU during the relevant time periods identified by medical experts. The prosecution argued that this information was indicative of her association with the deaths and attacks ($EA=d$). One key piece of evidence was a duty roster table that confirmed that she was present during relevant periods indicated by medical experts for the infants she was charged with attacking or murdering. Note that this does not necessarily mean she was on shift for the actual death or collapse of the baby. In some cases, she was on the preceding shift. Other evidence in this category includes door swipe data, and eyewitness testimony of her presence. 
\item Police evidence ($N=n$) consisting of documentation (notes) discovered by police that might suggest Letby's guilt. This evidence includes an alleged confession on a post-it note, medical records found at Letby's property, social media searches of the families of the babies, messages and cards written to the parents of the babies, and text messages about the babies sent to other employees at the hospital. 
\end{enumerate}

The four categories of evidence for the six possible storylines are shown in Figure \ref{CEG} as a sequence of edges. The associated edge probabilities are the probabilities that a juror might attach to that evidence, conditional on the root of the corresponding floret having occurred. For example, the top edge probability annotated $i$ after the $ES$ vertex is the probability of the observed increase in deaths, conditional on Letby being a serial killer, and the hospital having unsafe care. On the right hand side of the CEG, the leaves of the six storylines are gathered into those that support the prosecution, $\infty_p$, and those that support the defence, $\infty_d$. 

\subsection{The topology of the Letby Chain Event Graph}
\label{simpleCEG}

The jurors were faced with two collections of potential stories, represented by two different collections of root to sink paths. The prosecution case is that there was a serial killer on the unit who murdered or harmed the 13 babies in question ($k$), that the serial killer was Letby ($l$), that the unit may have been either substandard in its care ($s$) or provided a safe environment ($s^*$), that the increase in number of deaths ($i$) occurred as a result of Letby's actions (possibly in combination with substandard care), that the harm done to the babies occurred as the medical experts asserted it had occurred ($m$), that the chances of obtaining the duty roster table and other presence-related evidence ($d$) were low under all defence storylines and that the police evidence ($n$) was supportive of Letby being a serial killer. These stories are represented by the two paths
$\left(k,l,s,i,m,d, n\right)  $, $\left(k,l,s^*,i,m,d, n \right)$.

The defence case involves four possible stories: two associated with the absence of murders or attacks $\left(k^*,s,i,m, d, n\right) $, $\left(k^*,s^*, i, m, d, n \right)$ and two associated with the possibility that there was a murderer in the unit, but it was not Letby $\left(k, l^*, s,i,m, d, n\right)  $, $\left(k, l^*,s^*, i, m, d, n \right)$. 

Notice that, because we have assumed that the safety of the unit would not depend on whether or not there was a murderer, the three stages of the CEG labelled $S$ are the same colour. Both the probability of the observed number of deaths $i$, and medical evidence $m$, depend on whether there was a serial killer, as well as on the safety of the unit, but not on who the serial killer was. As a result, the first and third nodes from the top labelled $ES$ and $EM$ have the same colour, as do the second and fourth nodes from the top. 
The duty roster (and similar) evidence $d$ and the police evidence $n$ are the only categories of evidence that specifically link Letby to the deaths and collapses. We have assumed for these categories of evidence that they do not depend on whether care was substandard. The association evidence depends on whether there was a serial killer or not, but the police evidence does not. These assumptions are arguable because there are reasons why there might be dependence. For example, sub-standard care might be caused by insufficient staffing. If a small number of nurses are asked to work overtime as a result, they would likely be associated with more deaths and collapses. A nurse who has experienced sub-standard care might be more likely to experience feelings of guilt, which could explain much of the police evidence described. Nevertheless, these assumptions form a reasonable starting point and could easily be changed to form a slightly more complicated CEG, which could then be analysed in exactly the same way as we illustrate below. 

\subsection{Naive initial analysis of the CEG}

There are two storylines that seem likely to carry most of the probability. These two paths are $\left(k,l,s^*,i,m,d, n\right)$ (prosecution -- Letby was a serial killer and care was safe) and $\left(k^*,s,i,m,d, n\right)$ (defence -- there was no serial killer and care was sub-standard). If these key paths can be identified before any formal probability elicitation in advance of the trial, it can be helpful to extract them from the CEG and depict them separately to help barristers focus on the key lines of reasoning to be presented to the jury. 

Furthermore, and almost inevitably in a murder case like this, both of these key defence and prosecution storylines are\ a priori extremely unlikely - the challenge is to weigh up which of the explanations for the events is less unlikely than the other once the evidence has been embedded in the CEG. This issue of weighing up unlikely events is challenging when reasoning with legal evidence because there can be a temptation to argue that because one storyline is unlikely, the other must be true. This difficulty underlines the importance of following Forensic Science Regulator guidance to consider the probability of the evidence under at least two competing propositions \citepalias{fsrdeo26}. The CEG provides a framework to enable courts to reason in this way. 

\begin{figure}
    \centering

        \includegraphics[width=0.9\linewidth, trim={1cm, 11.5cm, 2cm, 6.5cm}, clip]{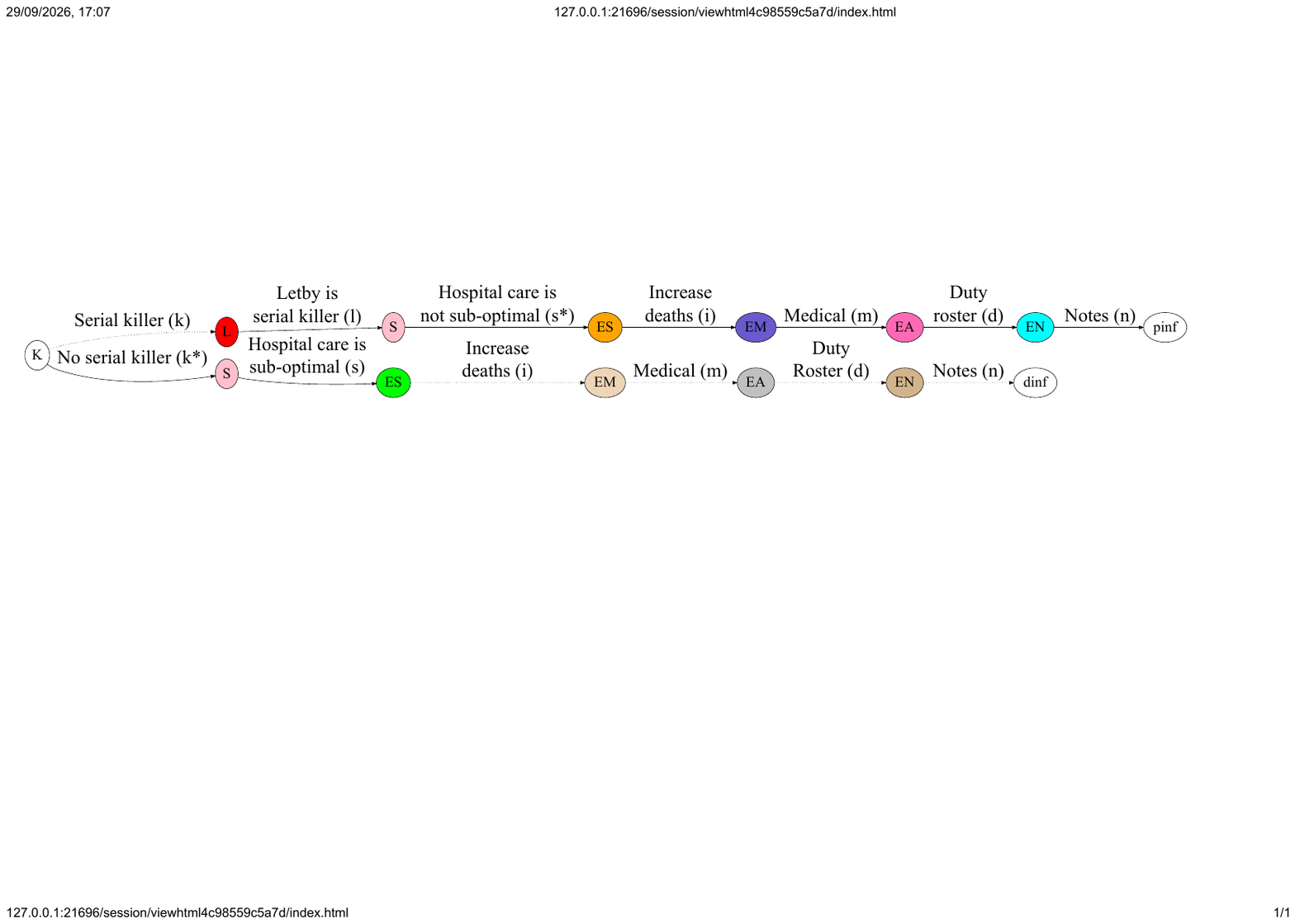}\\

    \includegraphics[width=0.9\linewidth, trim={1cm, 11.5cm, 2cm, 6.5cm}, clip]{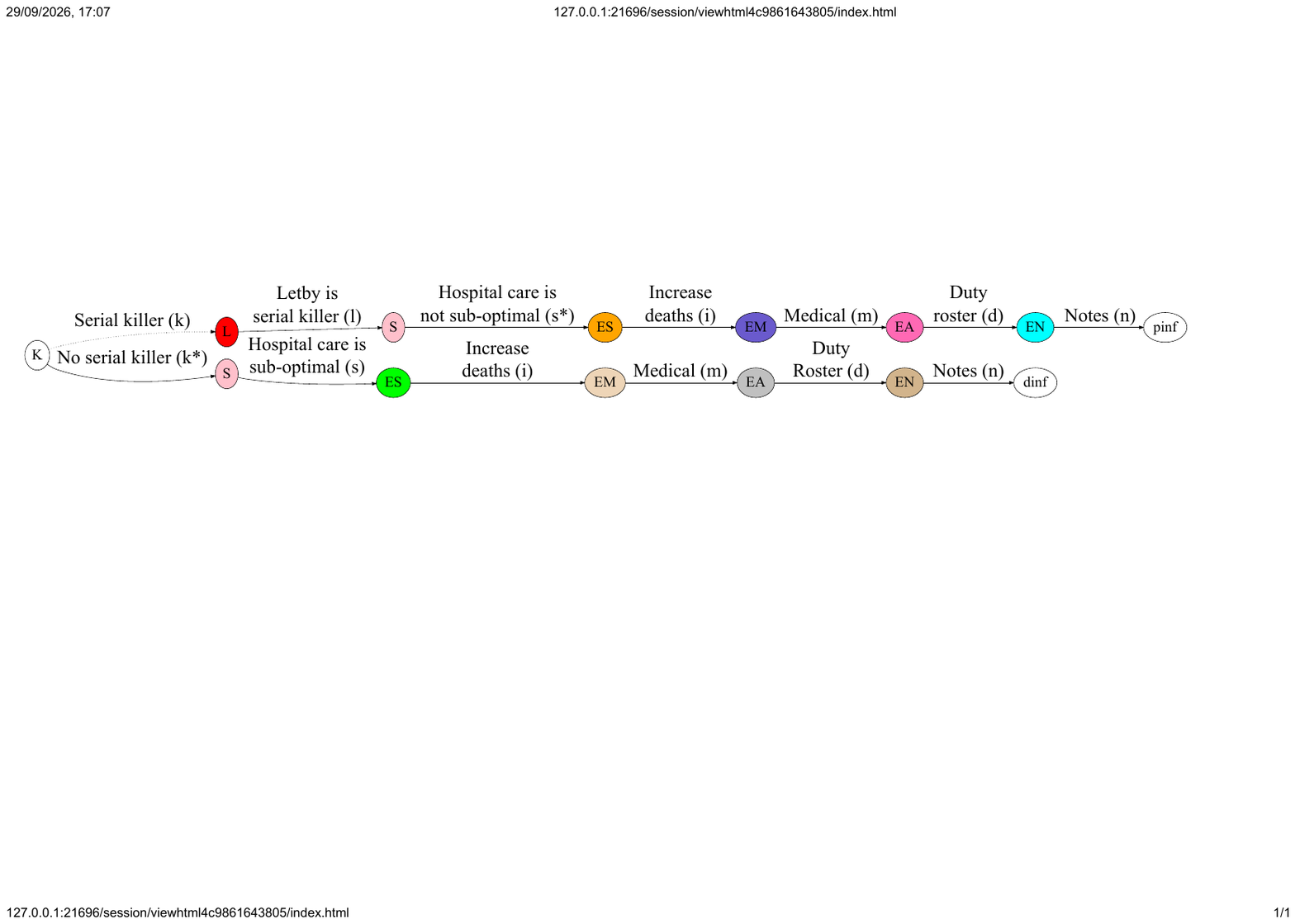}

    \caption{Chain Event Graphs containing just two key paths: prosecution (upper) and defence (lower). The top graph represents our understanding of the probabilities at the initial trial, with the bottom graph representing the probabilities post-trial. Vertices are shown as circles and edges as arrows. Dotted lines represent the weak (low probability) links in the chains.}
 \label{CEG_compare}
\end{figure}

To assist with weighing up which storyline is less unlikely it can be helpful to identify the links that a juror might think are weak in the chains of events in the CEG (i.e., edges with lower probabilities). The legal teams can then focus their efforts on better understanding these specific edges, without needing to do detailed analysis. Figure \ref{CEG_compare} draws the two key paths above, with the weaker links in the argument replaced by dotted lines. The top graph represents the arguments and probabilities that we think correspond to the original trial. In the lower graph, we integrate information that has become available post-trial. Justification for the labelling of the weak edges in these chains is given later in Section \ref{Quantifying_qual}.

In Figure \ref{CEG_compare} (top) there are four weak links in the defence case. There is just one in the prosecution case, which is the tiny probability that anyone would believe there was a serial killer on a neonatal ward before any evidence was collected. It is therefore likely that the four weak links in the defence case will dominate any scepticism the jury might have over whether there was a serial killer, and this is clear without any detailed probability elicitation being necessary. 

Since the trial, new evidence and analysis has been released publicly. Some of this new evidence has come from the Thirlwall Inquiry (e.g. further details on the hospital investigation of the deaths and collapses, and the RCPCH report), some from journalists, and some from new scientific analysis of the data and records associated with the case (e.g. an independent panel of medical experts re-analysed the medical records). Much of this new evidence has undermined arguments made by the prosecution at the original trial. Figure \ref{CEG_compare} (bottom) represents this change by replacing the four dotted lines in the top graph with solid lines to show that we might now believe that the four weak links in the defence case are no longer weak. Now the prior unlikeliness of there being a serial killer on the unit appears to win the day for the defence, since all the edges along the defence path are solid, while the weak link in the prosecution case remains. Thus we might now predict that a rational juror would not be sure that Letby was guilty. Note that all this analysis can be performed without explicitly quantifying the uncertainty of the juror.


The question is whether such a naive analysis - based simply on the graph for the two most likely competing propositions and rough assessments of the plausibility of the edge events - can lead to a reliable conclusion? To investigate this conjecture we next
investigate what a detailed Bayesian analysis might lead us to conclude.

\section{Quantifying strength of evidence using a CEG}

\subsection{Prior edge probability specification}
\label{Quantifying_qual}

On the assumption that the topology of the CEG in Figure \ref{CEG} is a faithful structural representation of a typical juror's beliefs about the competing storylines in the Letby case, then the CEG can be used as a normative framework to formally analyse the strength of evidence supporting the verdict. If the CEG is faithful to their beliefs then a rational juror will represent the probabilities $p(\infty_p)$ and $p(\infty_d)$, i.e. the probabilities associated with the prosecution and defence case, as the sum of the products of the edge probabilities along the two and four paths respectively. The CEG can help us understand why certain decisions were made in the trial and what the outcome of a future retrial might be given newly available evidence.

To complete a full Bayesian analysis reasonable prior probabilities must be assigned to the edges of the CEG. First, this must be done for the central issues of the trial, e.g. for the edges emanating from vertices labelled $K$ and $L$ that address whether there was a serial killer, and if so, whether the killer was Letby. The beliefs associated with these edges must be set by the jury before they have been made aware of any of the evidence or testimony in the trial. More precisely, the probabilities that need to be specified are $p(k)$ (the probability that there was a serial killer on the unit) and $p(l|k)$ (the probability that Letby was the killer given that there was a serial killer), from which we can derive $p(k^*)=1-p(k)$ and $p(l^*|k)=1-p(l|k)$. 

The next prior probability to be specified is $p(s)$, the probability that the hospital care was sub-standard. From this we can derive $p(s^*)=1-p(s)$. All three $S$ vertices have the same colour, corresponding to the assumption that $p(s)$ is not dependent on $k$ or $l$. This probability would be assigned having heard relevant evidence and testimony regarding the safety of the CoCH NNU. This might include testimony given by a plumber about sanitary issues, details on the staffing and occupancy of the ward in comparison to other hospitals, hospital policies and management, and any eyewitness testimony relevant to the safety of the unit. Two pieces of information emerged post-trial which would likely affect a juror's view on these edge probabilities. The first is the RCPCH report \citepalias{RCPCH}. The second is the recent spate of high profile problems with hospital maternity and neonatal wards, e.g., those in the Ockenden review \citep{Ockenden}.  Both of these could leave a juror to increase $p(s)$ post-trial. 


For the increase in deaths ($i$) four prior probabilities are needed -- $
p(i|k, s),p(i|k,s^*)$ the probability of the deaths given that there was a serial killer and the unit was either unsafe $s$ or safe $s^*$, and $ p(i|k^*,s^*),p(i|k^*,s)$, the probability of the deaths given that there was
no murderer, and the unit was respectively safe or unsafe. We assume that $p(i|k,l, s)=p(i|k,l^*, s)$ and $p(i|k,l,s^*)=p(i|k,l^*,s^*)$, i.e., that the probabilities depend on whether there was a serial killer or not, but not on who this serial killer was. 

No statistical evidence was given at trial in relation to these probabilities. It was claimed by the Crown Prosecutor that: `Prior to January 2015, the statistics for the mortality of the
babies in the neonatal unit at the CoCH
were comparable to other like units. However, over the next 18
months or so, there was a significant rise in the number of
babies who were dying and in the number of serious catastrophic
collapses.' \citep{transcript_Prosecution_opening}.  No statistician gave evidence in court to support this statement, and we are not aware of any statistical analysis that supported or refuted this statement, other than the raw numbers of deaths on the unit (1,3,3,2,3,8 from 2010 to 2015 inclusive with 5 to June 2016) and a basic qualitative analysis \citep{Thirlwall_stats_INQ0001888}. In particular, no statistical analysis was performed to investigate the impact of possible explanatory factors on the death rate. These factors include the medical condition of the infants and mothers involved, increases in the acuity of babies on the unit (see Table \ref{coch_admissions}), possible changes to hospital policies, and time correlation between deaths. To avoid misleading the jury, it is imperative that a qualified statistician is used to carry out and present such an analysis if claims of a significant increase are to be made at trial. Given the lack of any analysis and the strong but unsupported assertions made regarding the increased death rate at trial, it is easy to imagine that any juror might have assigned a low probability to both $p(i|k^*,s^*)$ and $p(i|k^*,s)$. 

\begin{figure}
		\centering
		\includegraphics[width=0.6\linewidth]{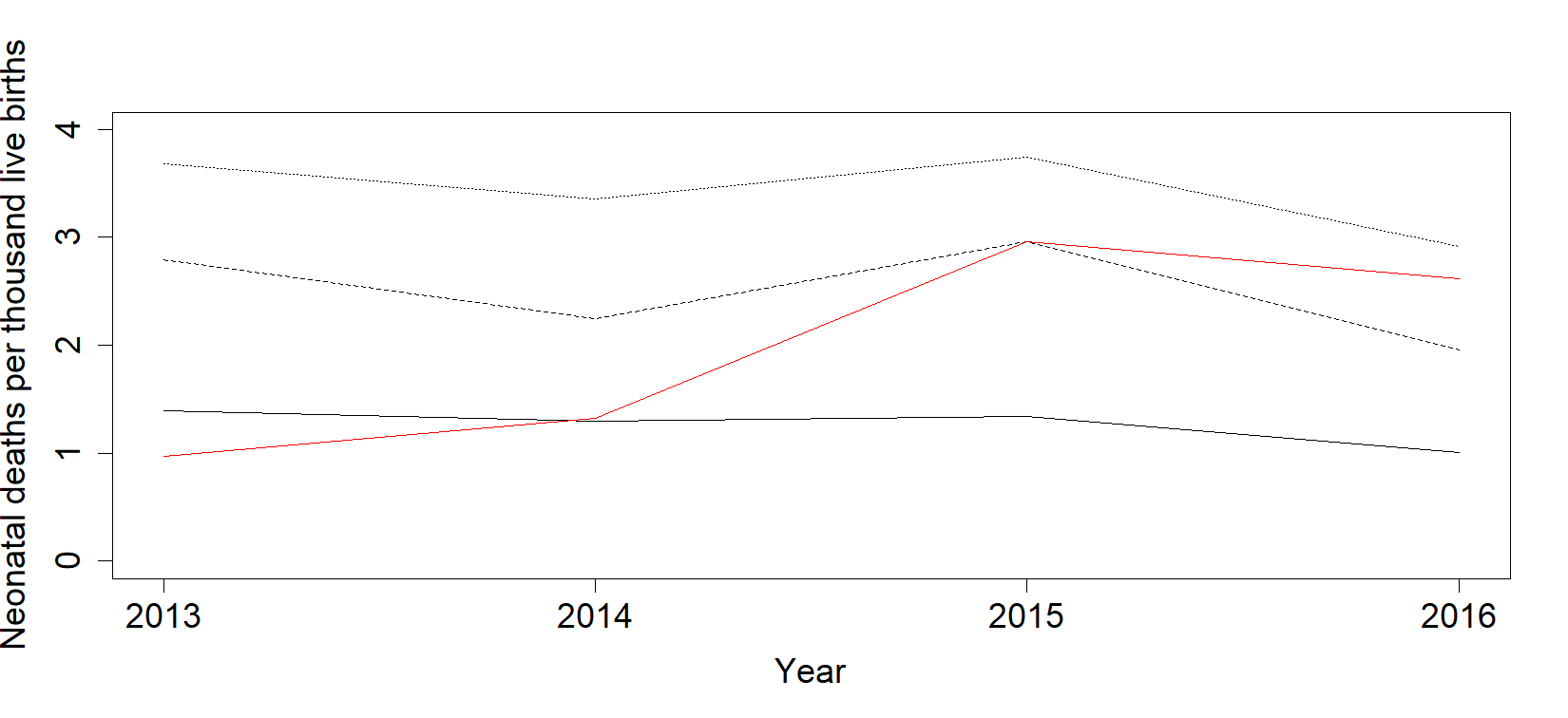}
		\caption{Median (solid black line), maximum (dotted black line) and 95\% quantile (dashed black line) neonatal deaths per thousand live births by year for known level two units as reported by MBRRACE. CoCH deaths per thousand live births shown as red line. }
		\label{fig:mbrrace_comp}
	\end{figure}

By the time of the trial (but not at the time of the investigation), Mothers and Babies: Reducing Risk through Audits and Confidential Enquiries across the UK \citep{mbrrace_uk} had begun to release mortality data from UK neonatal units, which would have enabled a more thorough statistical assessment of the probabilities $p(i|k*, s)$ and $p(i|k*, s*)$. Figure \ref{fig:mbrrace_comp} plots summary statistics associated with death rates across a selection of 40 level two trusts from 2013--2016 (see Appendix for details). The solid black line is the median across these level two trusts, the dashed line the approximate 95\% quantile (approximated by the 3rd highest value in that year),  and the dotted line the maximum. The solid red line is the CoCH death rate.

In 2015 the CoCH death rate was the third highest out of the 40 trusts and in 2016 it was the second highest. The trust with the highest death rate in 2016 (Derby Teaching Hospital NHS Foundation Trust) had a death rate very close to that of the CoCH in 2015 (2.68 per thousand Derby; 2.96 per thousand CoCH). Blackpool Teaching Hospital NHS Foundation Trust also had similar deaths rates across both years (2015: 2.73 per thousand Blackpool, 2.96 CoCH, 2016: 2.34 per thousand Blackpool, 2.617 CoCH).

Thus, the CoCH neonatal ward had a death rate which was high, but which was in line with those units with the worst performance. This conclusion is supported by the evidence of Professor Sir Spiegelhalter given at the Thirlwall Inquiry \citep{Thirlwall_spiegelhalter}, at which he said the CoCH death rate would `generally be sufficient to trigger an `alert' signal, although not extreme enough to be considered an outlier'. 

Table \ref{coch_admissions} presents some CoCH NNU admissions data that were released as part of the Thirlwall Inquiry. One striking point is that admissions in 2015 are roughly the same as in 2013 and lower than in 2014, but the number of care days is highest in 2015. These numbers translate to an average number of care days per admission in 2013 of 5.4, in 2014 of 7.2 and in 2015 of 9.3. The data suggest that from 2013 to 2014 the unit saw a substantial increase in babies of low gestational age and low birth weight (twice as many babies under 26 weeks and almost twice as many babies under 2kg), which could explain the increase in average number of care days per admission, as these high risk babies will tend to require a longer stay. From 2014 to 2015 the number of low gestational age and birth weight babies remained roughly the same, but the average care days per admission saw a similar rise as observed in 2013 to 2014. One explanation for this might be that the babies admitted were sicker. It is thus possible that the higher death rate is explained by sicker admissions, although much more data would be needed to test this theory. 

Based on the MBRRACE comparison across level two trusts, the evidence of Professor Sir Spiegelhalter, and possible increased acuity, a rational juror might revise their judgment of both $p(i|k^*,s)$ and $p(i|k^*,s^*)$ upward post-trial.

\begin{table}
\begin{center}
\begin{tabular}{| c |c c c c |}
\hline
Year& Gestational age & Birth weight less than 2kg &Admissions&Care\\
& less than 26 weeks&and gestational age 26 weeks or greater&&Days\\
\hline 
 2013 & 2 & 40 &445&2400\\  
 2014&  4  & 65&540&3900 \\  
 2015 &  5 & 70&445&4151 \\ 
     \hline
\end{tabular}
\end{center}
\caption{CoCH NNU admissions of low birth weight and low gestational age babies. Data from \citep{Thirlwall_stats_INQ0001888}. Data are transcribed from plots and the raw data were not available so these are estimates. Assumes that all infants admitted to the CoCH NNU at less than 26 weeks had a birth weight of less than 2kg \label{coch_admissions}.}
\end{table}

Subjective judgment would be needed to set $p(i|k,s), p(i|k,s^*)$ as there are likely no data available on deaths on hospital wards with serial killers. However, we note that there were 13 deaths on the CoCH neonatal ward between June 2015 and June 2016 inclusive\footnote{More if deaths occurring after transfer to another hospital are included}, and Letby was convicted of murdering seven infants. Thus, the probability $p(i|k,s^*)$ is not close to one -- in fact set against a long run average of 2.4 deaths between 2010 and 2014 (a rational assumption at the original trial), $p(i|k,s^*)$ is likely small.

We next move to the medical evidence ($m$). Again, four probabilities are needed - $p(m|k, s),p(m|k,s^*), p(m|k^*,s)$ and $p(m|k^*,s^*)$. These beliefs should be set based on the testimony of the medical expert witnesses in combination with medical evidence presented as part of this testimony. At trial, the medical experts set out their specifications of the likely methods of harm for each infant. These included air embolism, air injection through nasogastric tubes, and insulin poisoning. Specific evidence presented included x-rays for infants said to have been injected with air and the results of blood tests for infants said to have been poisoned with insulin. The medical experts also discussed whether these harms could have occurred to infants from accidental or natural causes, or whether they were likely the result of murder.

We assume that the probability of the medical evidence $m$ depends on whether there was a serial killer or not, but not on who the serial killer was. It could be argued that the method of killing, and hence the medical evidence, might depend on the identity of the killer. Perhaps a doctor would use different methods to those of a nurse or a hospital cleaner. We are not aware of any arguments made by the prosecution that the manners in which the infants died or were harmed were linked to the skills of a particular profession, and so we believe this to be a reasonable assumption. The advantage of using a CEG is that the assumption is made visually transparent by the topology of the graph and it could be easily tested by adjusting this topology. 

At trial, no medical expert evidence was led by the defence to suggest alternative causes for the deaths and collapses, but
several issues have arisen post-trial which affect the values assigned to the edges associated with the medical testimony. We now know that the main medical expert was aware that he was investigating the misconduct of a nurse, and was given unredacted medical records, so this potential bias must be factored into the assessment of the probabilities post-trial \citep{telegraph_unredacted}. A prestigious independent panel of medical experts re-analysed the medical notes post-trial and concluded that the deaths and collapses could be explained by natural causes \citep{lee2025panel}. Work by one of the members of this independent panel (Professor Shoo Lee) had been used as evidence against Letby in the trial but he disagreed with the way it had been interpreted. Academic publications have supported the defence \citep{zhou2025, ferguson2026pathophysiology} and the prosecution \citep{clarke2026rebuttal}.

The jury were unanimous on two counts of attempted murder, both said to be insulin poisoning. The evidence for these counts included laboratory tests, with multiple experts testifying that these tests indicated injection of exogenous insulin. Post-trial, considerable doubt has arisen in relation to these claims. New evidence suggests the tests are highly inaccurate, despite evidence being led as to their accuracy at trial \citep{huttonwilson2026}, and alternative explanations for the test results have been identified \citep{IsmailWH2026, chase2026inverted}.   

The duty roster table and other association evidence ($d$) has probably been the most controversial amongst statisticians \citep{private_eye_stats}. The CEG models the probabilities associated with these edges as dependent on whether there was a serial killer ($k$), and whether this serial killer was Letby ($l$), but not on whether the care was unsatisfactory ($s$). Thus, there are three probabilities to be specified: $p(d | k, l, m)$, $p(d|k, l^*, m)$ and $p(d|k^*, m)$. Modelling this evidence as it was presented at trial is problematic, because there were logical inconsistencies in its presentation. A visual duty roster table was presented showing medical events said to have resulted in harm, alongside information detailing which nurses were present for these events. However, the events themselves were selected subjectively by medical experts, and the chart only showed events for which Letby was present (for a subjectively applied definition of presence). Thus, any argument that this chart was evidence of a coincidence is invalid. 

It could be argued that the jury might reasonably have believed that:
\begin{enumerate}
    \item the medical experts were accurate, qualified and unbiased;
    \item they had analysed a set of collapses and deaths that were objectively selected by the police without bias;
    \item the evidence of Letby's association with the deaths (i.e., the duty roster chart) displayed all of the events leading to collapses and deaths that met some objective definition of malicious harm without reference to Letby's presence; and
    \item there was an objective definition of `presence' that was applied equally to all staff at the hospital.
    \end{enumerate}
Beliefs 1) and 3) above contradict the possibility of there being no serial killer. If the events met some objective definition of malicious harm, then it follows logically that there must be a serial killer. Thus, under the beliefs above,  $p(d|k^*, m)=0$. Also under these beliefs, $p(d | k, l, m)$ will be approximately one. If Letby killed or injured the infants, and there was some way of accurately detecting this and the associated timing, then she must have been present for the events associated with the deaths and incidents of harm. The challenge then, under beliefs 1-4), is to estimate a reasonable value for $p(d | k, l^*, m)$, which is equivalent to the probability that Letby would be present for the events of malicious harm by random chance. To estimate this, we might naively approximate $p(d | k, l^*, m)$ using the hypergeometric distribution, with density function $p(x)=\binom{h}{x} \binom{n}{s-x}/\binom{n+h}{s}$, for $x=0,1, \ldots, s$, where $x$ is the number of harm events at which Letby was present, $h$ is the total number of harm events between June 2015 and June 2016, $s$ is the number of shifts worked by Letby in that period (possibly adjusted to account for a different definition of presence to being on shift), and $n$ is the total number of possible shifts that did not have a harm event (see discussion on the problems with this approach below).  There were 23 shifts featuring harm events presented in the duty roster table at trial, and the table presented Letby as present at all of them, thus $x=h=23$\footnote{There were $25$ harm events presented, but two were on the same day as other events. Note that there are conflicting versions of the duty roster table featuring different numbers of events.}. Hospitals tend to be run on the basis of two shifts per day, thus $n$ is approximately $800-23=777$. We do not know the value of $s$, but it is likely to be approximately $150$ (on the basis of three 12 hour shifts per week over the period, minus 5 weeks of holiday). For all reasonable values of $s$, the probability $p(d | k, l*, m)$ calculated using the hypergeometric distribution is very close to zero. 

There are many reasons why a hypergeometric distribution, or similar simplistic approach, is not appropriate \citep{Gill_LdB}, including that:
\begin{itemize}
\item The harm events are not independent. Some correspond to the same infant, or to twins or triplets, and nurses' shifts cluster together in time, inducing possible associations between nurses and clusters of events.
\item Shifts are not interchangeable. There might be a higher risk of harm on certain shifts, e.g., night shifts.
\item More nurses would have been on duty when the unit was busy or had particularly unwell babies, which is precisely the time when the risk of harm would be highest.
\item Different nurses will have different qualifications and specialties and hence will have different expected rates of harm for babies under their care. 
\item The time period June 2015-June 2016 was selected precisely because Letby was associated with several deaths in that period. 
\item If there was another serial killer, there may be an association between the shifts of this killer and Letby. 
\end{itemize}
Of course, these issues are also relevant in any subjective consideration of probabilities associated with the duty roster evidence, and thus it is critical that if claims of coincidence are made in court, a qualified statistician explains the possible pitfalls in assessing such a probability. No statistician gave evidence in court, even though an association between Letby and the harm events was implied\footnote{E.g. the statement by the Crown Prosecutor that `the inexplicable collapses and deaths did have one common denominator – the presence of one of the neonatal nurses. That nurse was Lucy Letby', or the Judge's comment in his summing up that `The defendant was the only member of the nursing and clinical staff who was on duty at the time that the collapses of
the babies occurred and had associations with them at material times, either being the designated nurse or working in
the nursery'}. Thus, under the beliefs set out above, a rational juror might have believed at the first trial that the probability $p(d | k, l^*, m)$ was very small. 

Post-trial, information has emerged to suggest beliefs 1-4) do not hold. There is now considerable uncertainty over whether the doctors pre-selected the collapses and deaths for examination by the medical experts, favouring those at which Letby was present, whether there were other harm events that were not included in the duty roster table, whether possible harm events were excluded from the duty roster table because Letby was not there \citep{unherd_changes}, whether lack of redaction could have caused bias \citep{telegraph_unredacted}, and whether there was an objective definition of `presence'. Furthermore, it is clear that belief 3) is impossible to achieve. There is no objective definition of malicious harm -- this assessment was based on the opinion of medical experts and is subject to uncertainty, which must be carefully included in probability specifications. The post-trial debate about the medical evidence has increased this uncertainty. 

This new information has a major effect on the values of $p(d | k, l^*, m)$ and $p(d | k^*, m)$. The hypergeometric distribution can no longer be used as an approximation because we do not know $h$ or $n$ and the assumptions do not hold. The probability $p(d | k^*, m)$ is no longer zero because of the considerable uncertainty in the medical evidence. Collapses are particularly problematic, because there is no obvious, unbiased, objective definition of a collapse. But for both deaths and collapses, reliable medical evidence is needed to separate those that are malicious harm from those from natural causes. If harm events in the duty roster table were selected with a bias towards those at which Letby was present (either due to the doctors, or the medical experts), then the evidence of her presence at these events is meaningless. Thus, in the post-trial CEG, we might reasonably argue that the jury would assign a probability close to one for $p(d | k, l^*, m)$ and $p(d | k^*, m)$ because the various biases, problems with definitions, circular reasoning, and uncertainty in the medical evidence mean that it is entirely plausible that evidence $d$ could arise without a serial killer on the ward.

Further to the above, if harm events were identified that were subsequently discounted because Letby was not present, this will impact the probabilities assigned post-trial to the medical evidence, i.e. $p(m|k, s),p(m|k,s^*), p(m|k^*,s)$ and $p(m|k^*,s^*)$ because this finding would cast doubt on the reliability of the medical experts. 


We next move to the police evidence ($n$). The
jurors would need to quantify their beliefs $p(n|k,l)$ and $p(n|k, l^*, i)=p(n| k^*, i)$ . Here, we assume the probability associated with the police evidence in the case that there was no serial killer (or the killer was not Letby) depends on the increase in deaths, to allow for the stress that a nurse might experience in these conditions. It is important to assess this evidence in light of the full case circumstances to ensure that $n$ is used to help distinguish between the specific propositions put forward by prosecution and defence. An assessment of the behaviour of an individual conditional on them not having been accused of malicious harm is irrelevant. Use of CEGs or other Bayesian graphical models ensures that these dependencies are transparent. 

Post-trial, information has come to light to cast doubt on the police evidence, with reports that Letby was under considerable stress with an ongoing grievance procedure, and had been told to write down her thoughts as part of occupational therapy \citep{guardian_note}, and that it was normal for nurses to take home some handover notes \citep{hammond_notes}. We also note that two other nurses whose convictions were overturned (Lucia de Berk and Daniela Poggiali) were accused of similarly `strange' behaviour at trial. Thus, it is again feasible that post-trial a rational juror would revise $p(n|k, l^*, i)$ and $p(n| k^*, i)$ upward.

\subsection{Lower bounds on CEG computations}

Once probabilities have been specified, standard CEG algorithms can be used to assess the strength of evidence for the prosecution case versus the defence case. A rational juror's odds that Letby is guilty rather than innocent are given by the ratio
\[
\lambda\triangleq\frac{p(\infty_{p})}{p(\infty_{d})}%
\]
where $p(\infty_{p})$ and $p(\infty_{d})$ are calculated from the relevant products of probabilities:
\begin{align*}
p(\infty_{p})&=p(k)p(l|k)p(s)p(i|k,s)p(m|k,s)p(d|k,l,m)p(n|k, l)  + p(k)p(l|k)p(s^*)p(i|k,s^*)p(m|k,s^*)p(d|k,l,m)p(n|k, l)\\
& =p(k)p(l|k)p(d|k,l,m)p(n|k, l)\left\{p(s)p(i|k,s)p(m|k,s)+ p(s^*)p(i|k,s^*)p(m|k,s^*)\right\}, \mbox{ and }
\end{align*}
\begin{align*}
p(\infty_{d})  & = p(k)p(l^*|k)p(s)p(i|k,s)p(m|k,s)p(d|k,l^*,m)p(n|k, l^*, i)\\
&+p(k)p(l^*|k)p(s^*)p(i|k,s^*)p(m|k,s^*)p(d|k,l^*,m)p(n|k, l^*, i) +p(k^*)p(s)p(i|k^*,s)p(m|k^*,s)p(d|k^*,m)p(n|k^*,i)\\
&+p(k^*)p(s^*)p(i|k^*,s^*)p(m|k^*,s^*)p(d|k^*,m)p(n|k^*,i) \\
&=p(k)p(l^*|k)p(d|k, l^*, m)p(n|k,l^*,i)\left\{p(s)p(i|k,s)p(m|k,s)+p(s^*)p(i|k,s^*)p(m|k,s^*)\right\}\\
&+p(k^*)p(d|k^*,m)p(n|k^*,i)\left\{p(s)p(i|k^*,s)p(m|k^*,s)+p(s^*)p(i|k^*,s^*)p(m|k^*,s^*)\right\}
\end{align*}

The juror should find Letby guilty only if the ratio $\lambda$ is
extremely large, under the `so that you are sure' standard. Substituting, we note that the posterior odds of innocence are%
\begin{equation}
\frac{1}{\lambda}=\lambda(l^*)+\lambda(k^*),
\label{eq:lambda}
\end{equation}

where
\begin{align*}
\lambda(l^*)  & \triangleq\frac{p(l^*|k)p(d|k,l^*,m)p(n|k,l^*,i)}{p(l|k)p(d|k,l,m)p(n|k,l)} =\lambda_{1}(l^*)\lambda_{2}(l^*)\lambda_{3}(l^*)
\end{align*}
and the odds in this product are given by
\[
\lambda_{1}(l^*)\triangleq\frac{p(l^*|k)}{p(l|k)},\lambda
_{2}(l^*)\triangleq\frac{p(d|k, l^*, m)}{p(d|k, l,m)},\lambda_{3}%
(l^*)\triangleq\frac{p(n|k,l^*,i)}{p(n|k,l)}.%
\]
The odds
\begin{align*}
\lambda(k^*)  & \triangleq \frac{p(k^*)p(d|k^*,m)p(n|k^*,i)\{p(s)p(i|k^*,s)p(m|k^*,s)+p(s^*)p(i|k^*,s^*)p(m|k^*,s^*)\}}{p(k)p(l|k)p(d|k,l,m)p(n|k,l)\{p(s)p(i|k,s)p(m|k,s)+ p(s^*)p(i|k,s^*)p(m|k,s^*)\}}
\\
& =\left(  p(l|k)\right)  ^{-1}\lambda_{4}(k^*)\lambda_{2}(k^*)\lambda_{3}(k^*)\lambda^{\ast}(k^*),
\end{align*}

where
\begin{align*}
\lambda_{4}(k^*)  & \triangleq\frac{p(k^*)}{p(k)}%
,\lambda_{2}(k^*)\triangleq\frac{p(d|k^*,m)}{p(d|k,l,m)}, \lambda_{3}(k^*)\triangleq\frac{p(n|k^*,i)}{p(n|k,l)}\\
\lambda^{\ast}(k^*)  & \triangleq\frac{p(s)p(i|k^*,s)p(m|k^*,s)+p(s^*)p(i|k^*,s^*)p(m|k^*,s^*)}{p(s)p(i|k,s)p(m|k,s)+ p(s^*)p(i|k,s^*)p(m|k,s^*)}.%
\end{align*}
The odds $\lambda(k^*)$ are a formal measure of the posterior odds for the proposition that the incidents were all natural against the proposition that Letby murdered them, whilst
$\lambda(l^*)$ represents the odds that somebody else was the murderer, versus the proposition that it was Letby.

The odds $\lambda(k^*)$ can be slightly simplified by bounding from below. Regardless of whether there was a serial killer on the ward or not, we would expect the medical evidence $m$ to be at least as plausible under the proposition of the unit being unsafe versus safe. Similarly, we would expect the death rate to be at least as plausible were the unit unsafe rather than safe. From this, we can deduce that:
\begin{align*}
p(i|k^*, s)p(m|k^*,s)&\geq p(i|k^*,s^*)p(m|k^*,s^*)\\
p(i|k, s)p(m|k,s)&\geq p(i|k,s^*)p(m|k,s^*)
\end{align*}
And therefore, since $p(s)=1-p(s^*)$, that
\begin{equation*}
    \lambda^{\ast}(k^*) \geq \frac{p(i|k^*,s^*)p(m|k^*s^*)}{p(i|k,s)p(m|k,s)}.
\end{equation*}
It follows that
\begin{equation*}
    \lambda(k^*) \geq \lambda_4(k^*)\lambda_2(k^*) \lambda_3(k^*)\lambda_5(k^*)\lambda_6(k^*), \mbox{  where  } \lambda_{5}(k^*)   \triangleq\frac{p(i|k^*,s^*)}{p(i|k,s)}
 \mbox{ and }\lambda_{6}(k^*)\triangleq\frac{p(m|k^*,s^*)}{p(m|k,s)},
\end{equation*}
since $p(l|k)^{-1}\geq 1$.

Substituting this bound into \eqref{eq:lambda} gives
\begin{equation}
\frac{1}{\lambda} \geq \lambda_1(l^*)\lambda_2(l^*)\lambda_3(l^*)+\lambda_4(k^*)\lambda_2(k^*) \lambda_3(k^*)\lambda_5(k^*)\lambda_6(k^*).
    \label{eq:maininequality}
\end{equation}

The terms in \eqref{eq:maininequality} are written as simple functions of the edge probabilities, with each term including information from only one step of the various unfolding storylines. This means that probabilities can be given a straightforward interpretation, enabling us both to compute bounds on the formal odds of innocence and also to explain why, in the
light of the evidence being considered, they are either high or low


\subsection{Towards a Quantitative Analysis of the Strength of Evidence in the Lucy Letby
Case}

Section \ref{Quantifying_qual} presents a qualitative discussion of the prior edge probabilities that could be assigned to Figure \ref{CEG}. In this section, we test some plausible quantitative values given that discussion, and assess the impact on the posterior odds of innocence.  We present possible prior edge probabilities for the original trial and demonstrate how the CEG could be used to benchmark the quantitative assessments that an intelligent and rational juror might make in a future court, having been presented with all evidence now available. We do this with two possible future jurors, an average juror, and one very unsympathetic to Letby. We begin by calculating the lower bound given in \eqref{eq:maininequality}. Numerical assumptions are summarised in Table \ref{tab:letbyprobs}.

The first odds in \eqref{eq:maininequality} are $\lambda_1(l^*)$, i.e. the prior odds of Letby not being the perpetrator, conditional on there being a serial killer. There were 38 nurses in the duty roster table at trial, and thus it seems reasonable to suppose that a juror might have taken 37 ($(37/38)/(1/38)$) as reasonable odds, noting that these are prior to the evidence $i,m,d,n$. Post-trial, the duty roster has been criticised for containing only nursing staff, thus it might be reasonable to increase these odds to include the possibility of other staff members being the killer, to give prior odds of, say, around 100 (corresponding to 101 staff members). 

Next, we consider $\lambda_2(l^*)$, or the prior odds associated with the duty roster evidence, given propositions of Letby's involvement. As discussed in Section \ref{Quantifying_qual}, there are logical inconsistencies in this evidence, making it difficult to separate from the medical evidence $m$. At trial, however, the jury were led to believe that Letby's presence at the events was a coincidence that was indicative of guilt. Thus, at the trial, a rational juror might have erroneously concluded that, independently of the medical evidence, the odds $\lambda_2(l*)$ were small, say around one in ten thousand\footnote{Forensic Science Regulator guidance states that `It seems unlikely that, in the absence of a relevant, high quality data set, a LR of $>1000$ would be obtained for a single observation` \citepalias{fsrdeo26}. Counting the duty roster evidence as one observation, and noting that no statistical analysis was done, this suggests that the odds should be greater than 1 in 1,000. Thus, 1 in 10,000 is favourable to the prosecution.}. Post-trial, it is clear that the problems discussed in Section \ref{Quantifying_qual} make the duty roster association irrelevant, and thus plausible odds to assign are 1. 

One might argue that an unsympathetic juror would take the evidence of Letby's presence at 10 deaths of 13 in place of the duty roster table, even were the roster deemed irrelevant, as a death can be objectively defined. The challenges of estimating a robust probability for this are set out in Section \ref{Quantifying_qual}, and bias is still an issue, as the time period over which the deaths were counted was chosen because Letby was associated with more deaths over that period. The medical condition of the babies must also be considered, as if they were expected to die of natural causes, it is difficult to see how any probabilistic association is suspicious. The odds $\lambda_2(l^*)=\frac{p(d|k^*,m)}{p(d|k,l,m)}$ require both $p(d|k^*,m)$ and $p(d|k,l,m)$ to be specified (i.e. the probabilities of the association evidence conditional on no serial killer, and on Letby being a serial killer). If taking the association evidence to be that Letby was present for 10 in 13 deaths, then a very unsympathetic juror might assign $p(d|k^*,m)$ to be around 1 in 10,000 and $p(d|k,l,m)$ to be around 1 in 10. Note that $p(d|k,l,m)$ is not one, because even in the event that she was a killer, she was still present at 3 of 6 deaths that she had nothing to do with. We thus set $\lambda_2(l^*)$ to 1 in 1,000 for an unsympathetic juror. 

Next, we come to $\lambda_3(l^*)=\lambda_3(k^*)$, the odds associated with the police evidence. During the trial, considerable evidence said to implicate Letby was put forward, including a supposed confession, and medical records found at her home. Thus, we might again assign small odds of around 1 in 1,000 here. Post-trial, as in Section \ref{Quantifying_qual}, experts have come forward to dispute this evidence. Thus, post-trial, a sympathetic juror might plausibly reduce these odds to 1 in 10, and an unsympathetic juror to 1 in 100.  

The odds $\lambda_4(k^*)$ are the odds of there being no serial killer on the CoCH NNU. Clearly, before observing the other evidence, these odds are extremely high. \citep{Forrest} states that the probability of an individual healthcare worker being a serial killer is of the order of 1 to 2 in a million:
\begin{quote}
    `Typically between 5 to 10 deaths are associated with each [murder] case and the incidence seems to be of the order of 1 to 2 reported cases per million persons working directly with patients per year'
\end{quote}
For consistency with $\lambda_1(l^*)$, odds of around 25,000 might be assumed for the trial, corresponding to one of the roughly 40 nurses being a serial killer, reducing to 10,000, post-trial, having included other staff.

Next, $\lambda_2(k^*)$ are the odds associated with the duty roster evidence, but under propositions of no serial killer versus Letby was the serial killer. As in Section \ref{Quantifying_qual}, if one believes that even one of the events on the duty roster table is malicious harm, then these odds must logically be zero. However, we suppose that a rational juror at the original trial might have factored in a small uncertainty in whether the identified events were malicious harm, meaning that given the other assumed beliefs in Section \ref{Quantifying_qual}, they assign small odds to $\lambda_2(k^*)$, say of the order of 1 in 10,000. Post-trial, as for $\lambda_2(l^*)$, the problems with this evidence make odds around one plausible. As for $\lambda_2(l^*)$, we assume a very unsympathetic juror will instead consider her presence at 10 of 13 deaths. Assuming no correlation between Letby's shifts and those of the real killer, $\lambda_2(k^*)\approx \lambda_2(l^*) \approx 1/1,000$.

Next, $\lambda_5(k^*)$ are the odds of the death rate given propositions of no serial killer and safe care versus propositions of a serial killer and unsatisfactory care. Although no statistical analysis was done at trial, we assume that in the case of no serial killer and a safe hospital, a rational juror would compare the death rate in 2015--16 with the death rate on the CoCH NNU in previous years, assuming that there are no possible explanatory variables, giving roughly $p(i|k^*,s^*)=0.0022$\footnote{This is the probability of 13 or more deaths in the 18 months from January 2015 to June 2016, using a Poisson model with long-run mean following a Gamma distribution. The assumed mean and standard deviation over 12 months for the Gamma distribution were 2.4 and 0.9 respectively. These estimates were based on CoCH NNU annual deaths of 1,3,3,2,3 from 2010-2014. This is a similar methodology to that used by Professor Sir Spiegelhalter in the Thirlwall Inquiry \citep{Thirlwall_spiegelhalter}. We use 18 months (rather than 13) to minimise the effect of time selection bias: the June 2015-June 2016 period was selected precisely because there were more deaths.}. The probability $p(i|k,s)$ is then approximately one, with the combination of a serial killer and an unsafe hospital explaining the increased death rate. 

Post-trial, we have learned that: increased acuity might explain an increased death rate, the medical condition of the infants and their mothers must be factored into calculations, and that deaths are likely not independent through time. Thus, a rational juror post-trial should think $p(i|k^*,s^*)$ is bigger than 0.0022. Without data on the infants, and a longer admissions history, it is impossible to say by how much, but using the same calculation as above, with a doubled long-run mean (to mirror the rough doubling of very premature and low birthweight babies, and care days per admission in Table \ref{coch_admissions}) might suggest $p(i|k^*,s^*)$ is at most 0.05. We assume a very unsympathetic juror would instead only increase the long run death rate by a third, giving roughly $p(i|k^*,s^*)=0.01$.

Lastly, the odds $\lambda_6(k^*)$ are those of the medical evidence, under propositions of no serial killer and acceptable care versus a serial killer and unsatisfactory care. During the trial, extensive medical testimony was presented to suggest that these odds were very small. No expert evidence gave alternative explanations for the deaths or collapses,
so a reasonable juror might assign odds of the order of one in 10,000. Post-trial, as described in Section \ref{Quantifying_qual}, there is now considerable doubt as to the reliability of the medical evidence. Thus, plausible odds for an average juror might be 1 in 10 at most, and 1 in 100 for an unsympathetic juror. 

\begin{table}[h]
\centering
\begin{tabular}{|c|c|c|c|}
\hline
Odds & During trial & Post-trial: & Post-trial:\\ 
&&Average juror&Very unsympathetic juror\\
 \hline
$\lambda_1(l^*)$: Letby was killer           & 37        & 100     & 100 \\ \hline
$\lambda_2(l^*)$: Association                & 1/10,000  & 1       & 1/1,000 \\ \hline
$\lambda_3(l^*)$: Police                     & 1/1,000   & 1/10    & 1/100 \\ \hline
$\lambda_4(k^*)$: Serial killer on ward       & 25,000    & 10,000  & 10,000 \\ \hline
$\lambda_2(k^*)$: Association                & 1/10,000  & 1       & 1/1,000 \\ \hline
$\lambda_3(k^*)$: Police                     & 1/1,000   & 1/10    & 1/100 \\ \hline
$\lambda_5(k^*)$: Death rate increase         & 0.0022    & 0.05    & 0.01 \\ \hline
$\lambda_6(k^*)$: Medical evidence            & 1/10,000  & 1/10    & 1/100 \\ \hline
{\bf Posterior odds of innocence}                  & $4 \times 10^{-6}$ & 15 & $1 \times 10^{-3}$ \\ \hline
\end{tabular}

\caption{Plausible values for the odds in \eqref{eq:maininequality}, considered both during the trial and post-trial, with new evidence having emerged. The possible views of both an average juror and a very unsympathetic juror are given. Overall figures are a lower bound}
\label{tab:letbyprobs}
\end{table}

Table \ref{tab:letbyprobs} summarises the numerical assumptions, with overall posterior odds in the bottom row. It is clear that at trial, given the evidence as presented, a rational juror might well return a guilty verdict, with odds of the order of one in a million of innocence (although note that this is a lower bound), consistent with the verdict. However, post-trial the lower bound on the odds is 15 for an average juror and 1 in 1,000 for a very unsympathetic juror, so the odds might be in favour of innocence, depending on the composition of the jury. Interestingly, the odds are fairly insensitive to most of the edge probabilities in the ranges given, depending mainly on the first three rows, highlighting the importance of the association evidence.  

One problem with using lower bounds as above is that storylines associated with an unsafe unit are missed, when these are arguably the most plausible, given the RCPCH report. A possible full set of prior edge probabilities for a rational juror are given in Table \ref{tab:letbyprobs_full}, again for the original trial, and for both an average and a very unsympathetic juror, given new evidence post-trial. 

The juror's probability of an unsafe unit is set to one in ten for the original trial, and one in two  (average) or one in four (unsympathetic) post-trial, to account for the RCPCH report and known issues with neonatal care in general. The probability of the death rate conditional on the unit having a serial killer and being safe is set to 0.2 at the trial, and either 0.7 or 0.35 post-trial\footnote{These are the probabilities of 6 or more deaths, i.e. the remaining deaths of the 13 after the 7 Letby was said to have murdered, using the probability model and parameters for a safe unit as above.}. To get $p(i|k^*, s)$ the mean death rate used for  $p(i|k^*, s^*)$ is doubled to reflect increased deaths from decreased safety\footnote{The probability of 0.67 post-trial is in line with Figure \ref{fig:mbrrace_comp}, where the CoCH is shown as having a death rate corresponding to an unsafe unit.}. The association edge probabilities are as for the analysis above, again with the unsympathetic juror setting $p(d|k,l,m)=1/10$ to represent the probability of Letby being present at 3 in 6 deaths (those she did not murder) and $p(d|k,l^*,m)=p(d|k^*,m)=1/10,000$, to represent her presence at 10 in 13 deaths. 

The edge probabilities associated with the medical evidence conditional on the unit being unsafe are increased by a factor of two relative to the edges that condition on the unit being safe, to recognise that an unsafe unit is more likely to result in deaths that might be mistaken for deliberate harm. This point was made by the post-trial medical expert panel, where it was said that poor care had contributed to the deaths of infants \citep{lee2025panel}.

\begin{table}[h]
\centering
\begin{tabular}{|l|l|l|l|}
\hline
Prior edge probability & During trial & Post-trial: & Post-trial: \\
&&average juror&very unsympathetic juror\\
\hline
$p(k)$: serial killer             & 1/25,000 & 1/10,000 & 1/10,000 \\
\hline
$p(l|k)$: Letby was killer           & 1/40     & 1/100    & 1/100 \\
\hline
$p(s)$: sub-standard care             & 1/10     & 1/2      & 1/4 \\
\hline
$p(i|k,s)$: death rate (killer, unit unsafe)        & 1        & 1        & 1 \\
\hline
$p(i|k,s^*)$: death rate (killer, unit safe)      & 0.2      & 0.7      & 0.35 \\
\hline
$p(i|k^*,s)$: death rate (no killer, unit unsafe)      & 0.05     & 0.67     & 0.2 \\
\hline
$p(i|k^*,s^*)$: death rate (no killer, unit safe)    & 0.0022   & 0.05     & 0.01 \\
\hline
$p(m|k,s)$: medical (killer, unit unsafe)        & 1        & 1        & 1 \\
\hline
$p(m|k,s^*)$: medical (killer, unit safe)      & 1        & 1        & 1 \\
\hline
$p(m|k^*,s)$: medical (no killer, unit unsafe)       & 1/5,000  & 1/5      & 1/50 \\
\hline
$p(m|k^*,s^*)$: medical (no killer, unit safe)    & 1/10,000 & 1/10     & 1/100 \\
\hline
$p(d|k,l,m)$: association (Letby killer)      & 1        & 1        & 1/10 \\
\hline
$p(d|k,l^*,m)$: association  (another killer)    & 1/10,000 & 1        & 1/10,000 \\
\hline
$p(d|k^*,m)$: association (no killer)      & 1/10,000 & 1        & 1/10,000 \\
\hline
$p(n|k,l)$: police  (Letby killer)       & 1        & 1        & 1 \\
\hline
$p(n|l^*,i)$: police (Letby not killer)      & 1/1,000  & 1/10     & 1/100 \\
\hline
\end{tabular}
\caption{Plausible priors for the edge probabilities for the full CEG in Figure \ref{CEG}, considered both during the trial and post-trial, with new evidence having emerged. Probabilities assigned for both an average and a very unsympathetic juror.}
\label{tab:letbyprobs_full}
\end{table}

After conditioning on the facts of the case, the CEG in Figure \ref{CEG} has six possible storylines. The prior path probabilities of these storylines, for the plausible edge probabilities specified in Table \ref{tab:letbyprobs_full}, are in Table \ref{tab:path_probs}. All of the path probabilities are very small. This is expected, as by nature many criminal trials involve assessing the relative probabilities of unusual events. The most probable storylines during the trial were those corresponding to Letby being a serial killer (paths 1 and 2), as anticipated in Figure \ref{CEG_compare}. Post-trial, the most probable storyline for an average juror is when there is no serial killer but the  hospital is unsafe (again, as anticipated in Figure \ref{CEG_compare}). However, this assessment is very sensitive to the choice of edge probabilities, as an unsympathetic juror might still find paths 1 and 2 the most probable. 

\begin{table}[ht]
\centering
\begin{tabular}{lccc}
  \hline
Storyline & During trial & Post-trial: & Post-trial: \\ 
&&Average&unsympathetic\\
  \hline
Path 1: $k,l,s$ (killer, Letby, unsafe unit)& 1.00 $\times 10^{-7}$ & 5.00$\times 10^{-7}$ & 2.50$\times 10^{-8}$ \\ 
  Path 2: $k,l, s^*$ (killer, Letby, safe unit) & 1.80$\times 10^{-7}$ & 3.50$\times 10^{-7}$ & 2.63$\times 10^{-8}$ \\ 
  Path 3: $k, l^*, s$ (killer, not Letby, unsafe unit) & 3.90$\times 10^{-13}$ & 4.95$\times 10^{-6}$ & 2.48$\times 10^{-11}$ \\ 
  Path 4: $k, l^*, s^*$ (killer, not Letby, safe unit) & 7.02$\times 10^{-13}$ & 3.47$\times 10^{-6}$ & 2.60$\times 10^{-11}$ \\ 
  Path 5: $k^*, s$ (no killer, unsafe unit)& 1.00$\times 10^{-13}$ & 6.70$\times 10^{-3}$ & 1.00$\times 10^{-9}$ \\ 
  Path 6: $k^*, s^*$ (no killer, safe unit)& 1.98$\times 10^{-14}$ & 2.50$\times 10^{-4}$ & 7.50$\times 10^{-11}$ \\ 
   \hline
   Posterior odds of innocence& 4 $\times 10^{-6}$& 8000& 2 $\times 10^{-2}$ \\
\end{tabular}
\caption{Prior path probabilities for the full CEG during the trial, and post-trial for both an average and an unsympathetic juror.} 
\label{tab:path_probs}

\end{table}

Table \ref{tab:path_probs} also gives the posterior odds of innocence for the three edge probability scenarios. Pre-trial, the odds are roughly 4 $\times 10^{-6}$, i.e. odds strongly in favour of guilt. Post-trial, the results are sensitive to the edge probabilities, rising to 8,000 for an average juror (i.e., strongly in favour of innocence), but down to 2 in 100 for an unsympathetic juror.  

All the priors in Tables \ref{tab:letbyprobs} and \ref{tab:letbyprobs_full} are estimates and would depend on the composition of a jury, how well the evidence was presented and rebutted, and any new evidence that might come to light. Many of the odds would therefore need to be given wide error bars. This reflects reality in the courtroom, where many pieces of evidence are both subjective and associated with a great degree of uncertainty, but jurors must still make decisions. Nevertheless, to have odds of innocence post-trial that might suggest guilt requires edge probabilities that seem quite extreme given the new information that has come to light post-trial. The main changes pre- to post-trial are those associated with the medical evidence and the association evidence. Recently released information that one of the medical expert witnesses was barred from practice at the time of the trial add further to the concerns associated with both of these pieces of evidence \citep{Hindmarsh}. 

\section{Sensitivity analysis}

To test robustness of the path probabilities and posterior odds to the specified edge probabilities, we next perform a sensitivity analysis by assigning probability distributions to edge probabilities. 

Probabilities $p(k)$, $p(l|k)$, $p(i|k,s)$, $p(m|k,s)$, $p(m|k, s^*)$ and $p(n|k,l)$ are kept fixed at the post-trial values in Table \ref{tab:letbyprobs_full}, as these are either approximately one, or ($p(k)$, $p(l|k)$), not associated with any evidence at trial. The remaining edge probabilities are assigned a beta distribution, except those for the death rate ($i$). The mean of the beta distribution is set to the prior of an average juror, with the lower 5th percentile set to the prior of a very unsympathetic juror. For the association evidence we take as the central assumption the view of the unsympathetic juror, setting the means to $p(d|k^*,m)=p(d|k, l^*, m)=1/10,000$ and $p(d|k,l,m)=1/10$, with $1/30,000$ and $1/20$ for the 5th percentile, respectively. We do this: 1) because the prosecution could plausibly raise the statistic of Letby's presence at ten of 13 deaths in response to a rebuttal of the duty roster evidence, and 2) to illustrate that our conclusions still hold even when these edge probabilities are very small.  

For the increase in deaths, we model the underlying mean rate of deaths rather than the edge probabilities directly, for consistency with reasoning in Table \ref{tab:letbyprobs_full}. The mean rate is set to $2 \times 2.4$ for $p(i|k^*, s^*)$ (i.e. two times the long run rate, to account for exposure to increased acuity), with lower bound $1.33 \times 2.4$. The multiplier of the rate is denoted $\tau$ and modelled with a lognormal distribution. The same rate is used to compute $p(i|k, s^*)$, i.e., the probability of the 6 deaths not included on the indictment. For $p(i|k^*, s)$, an additional multiplier $\tau_s$ is modelled, again with a lognormal distribution, to further increase the underlying death rate in response to poor care. The mean of $\tau_s$ is set to two, with 5th percentile 1.33. The rate used to compute $p(i|k^*, s)$ is $2.4\tau \tau_s$. All assumptions are summarised in the Appendix. 

Figure \ref{fig:sens} displays variation in the posterior odds of innocence as each edge probability changes, integrated over the distributions assigned to the remaining parameters. The odds are clearly sensitive to several of the edge probabilities, e.g., $p(n|k^*,i)$, $p(m|k^*, s)$, and $p(d|k^*, m)$. If any of these probabilities are thought to be extremely small, the odds decrease below one. More importantly, the odds are very uncertain. Most of the 95\% interval is above 0.1, with the mean and median almost always above 1 except for very extreme probabilities. If data had been collected and analysed in line with procedures in place at the time \citep{DoH2011}, then uncertainty in some of these edge probabilities could be reduced, leading to reduced uncertainty in the overall odds.

\begin{figure}
    \centering
    \includegraphics[width=0.85\linewidth]{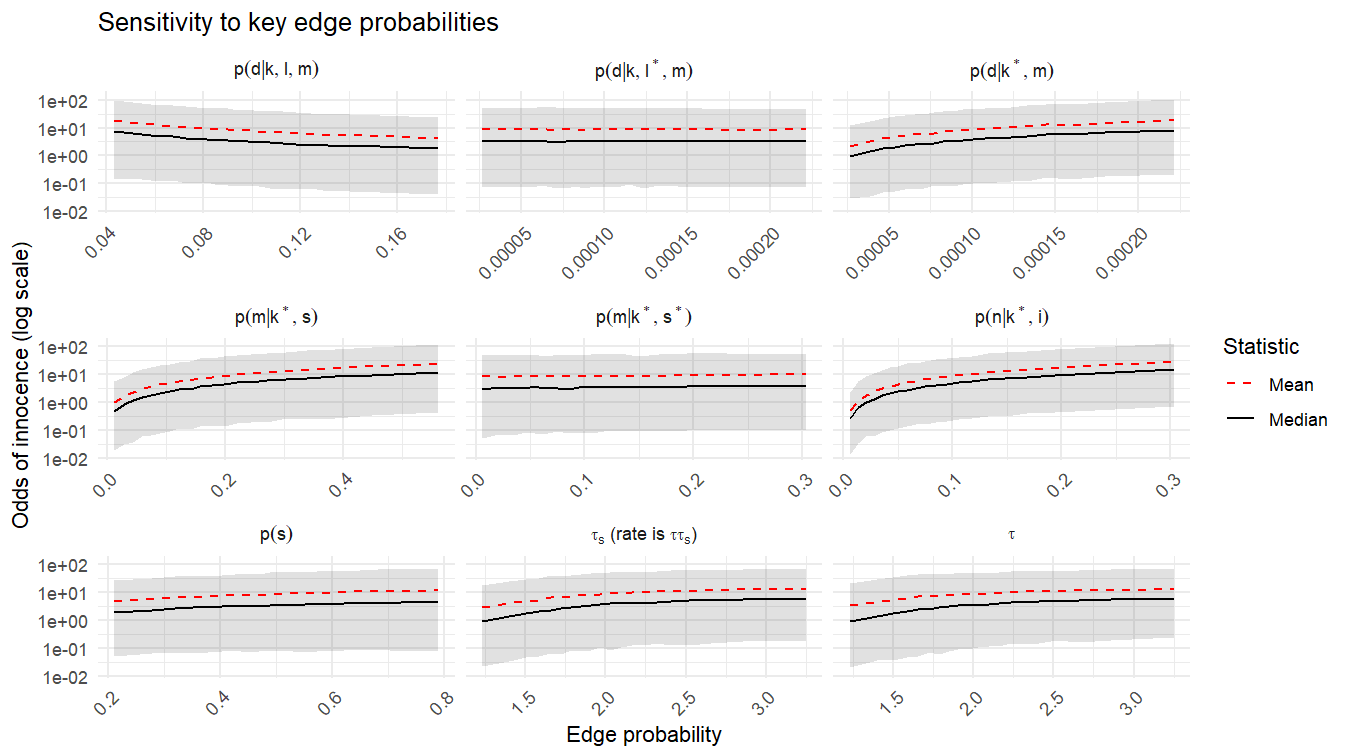}
    \caption{Mean, median and 95\% interval (shaded area) of odds of innocence as edge probability varies, integrated over uncertainty in the remaining (key) parameters.}
    \label{fig:sens}
\end{figure}

\section{Discussion}

The analysis above is not meant to be definitive. It simply describes how we believe a rational juror would have found Letby guilty given the evidence they were presented with at the original trial, and how another, faced with new information that has emerged post-trial, could come to a very different view. Our analysis suggests that most plausible values for the prior edge probabilities post-trial would result in odds in favour of innocence, except in the case of a very unsympathetic juror. We do not dispute that other information or analysis that emerges might change our overall assessment.

Individuals in any future jury might make different judgments. However, work by \citep{Shengelia} suggests that reasoning by jurors broadly follows the type of Bayesian analysis we present here, albeit in simpler contexts. Indeed, our judgments for the original trial align with the real guilty verdict. We would thus contend that the odds presented for a future trial are plausible predictions of the verdict a jury might now return. In contrast to the original trial, when we might expect jurors to have assigned vanishingly small probabilities to the edges associated with the medical, police, association, and death rate evidence, all of these are now at least partially rebutted, suggesting that extremely small probabilities are no longer appropriate, and that Letby's defence case has become more plausible.

There are two other useful conclusions that can be taken from this work. Firstly, it is clear from the low prior probabilities of the storylines that it is extremely important to follow Forensic Science Regulator guidance to evaluate evidence under at least two competing propositions \citepalias{fsrdeo26}, to avoid a situation where one unlikely path is taken as evidence of guilt. CEGs make it impossible to avoid this, because both prosecution and defence storylines are explicitly compared in the same graph. In the Letby case, the CEG forces us to confront the question of whether the increase in deaths and medical evidence are really that unlikely in an unsafe hospital with no serial killer: the importance of this question is illustrated by the varying probabilities associated with path 5 in Table \ref{tab:path_probs}. 

Secondly,  both the association evidence and the death rate evidence are influential in determining the posterior odds, but are also highly uncertain. With proper data, these edges would not be so uncertain. Had statistical advice been followed for both the collection and analysis of hospital data at the original trial \citep{HSK, guardian_jane}, the uncertainty in these edges could have been greatly reduced, potentially leading to different decisions, even at the original trial.



\section{Declaration of interest}

Wilson has provided a pro bono expert witness report to the Criminal Cases Review Commission in the case
R v Lucy Letby. This paper is based entirely on publicly available information. 

\section{Acknowledgments}

The authors are grateful to Dr Gail Robertson for help developing initial versions of the CEG.

\bibliography{refs}

\section*{Appendix: trusts included as level two units in 2015--16}

The following trusts were taken as comparator hospitals for the CoCH in 2015 in Figure \ref{fig:mbrrace_comp}. To obtain this list, hospitals listed as local neonatal units (i.e., level 2 units) on the 2015 National Neonatal Audit Programme on 2014 data, written by the Royal College of Paediatrics and Child Health (RCPCH) \footnote{\url{https://www.rcpch.ac.uk/sites/default/files/NNAP_2015_Annual_Report_on_2014_data.pdf}} were reconciled with the trusts listed on the 2015 perinatal MBRRACE report \footnote{Tables 10-12 in \url{https://www.npeu.ox.ac.uk/assets/downloads/mbrrace-uk/reports/MBRRACE-UK-PMS-Report-2015\%20FINAL\%20FULL\%20REPORT.pdf}
}. It was not always straightforward to establish a correspondence between the trusts in the MBRRACE study and the hospitals in the RCPCH report, as many of the hospitals and trusts have changed their names and merged since 2015. Trusts can also contain multiple neonatal units of different levels. Trusts were included in the list below only if it was possible to establish with reasonable confidence that all neonatal units within the trust were level two units. Given the difficulty of putting together this list, it is very likely that it is a subset of the actual trusts containing only level two units at the time. 

\vspace{2em}

\noindent Airedale NHS Foundation Trust\\
Barnsley Hospital NHS Foundation Trust\\
Basildon and Thurrock University Hospitals NHS Foundation Trust\\
Blackpool Teaching Hospitals NHS Foundation Trust\\
Buckinghamshire Healthcare NHS Trust\\
Calderdale and Huddersfield NHS Foundation Trust\\
Chesterfield Royal Hospital NHS Foundation Trust\\
Colchester Hospital University NHS Foundation Trust\\
Countess of Chester Hospital NHS Foundation Trust\\
Croydon Health Services NHS Trust\\
Derby Teaching Hospitals NHS Foundation Trust\\
Dorset County Hospital NHS Foundation Trust\\
Gloucestershire Hospitals NHS Foundation Trust\\
Great Western Hospitals NHS Foundation Trust\\
Hampshire Hospitals NHS Foundation Trust\\
Kettering General Hospital NHS Foundation Trust\\
Kingston Hospital NHS Foundation Trust\\
Milton Keynes University Hospital NHS Foundation Trust\\
North Middlesex University Hospital NHS Trust\\
Northampton General Hospital NHS Trust\\
Peterborough and Stamford Hospitals NHS Foundation Trust\\
Poole Hospital NHS Foundation Trust\\
Royal Berkshire NHS Foundation Trust\\
Royal Cornwall Hospitals NHS Trust\\
Royal Devon and Exeter NHS Foundation Trust\\
Royal United Hospitals Bath NHS Foundation Trust\\
Salisbury NHS Foundation Trust\\
Southend University Hospital NHS Foundation Trust\\
Tameside Hospital NHS Foundation Trust\\
Taunton and Somerset NHS Foundation Trust\\
The Hillingdon Hospitals NHS Foundation Trust\\
The Ipswich Hospital NHS Trust\\
The Princess Alexandra Hospital NHS Trust\\
The Queen Elizabeth Hospital King's Lynn NHS Foundation Trust\\
The Rotherham NHS Foundation Trust\\
The Shrewsbury and Telford Hospital NHS Trust\\
University Hospital of South Manchester NHS Foundation Trust\\
Warrington and Halton Hospitals NHS Foundation Trust\\
Whittington Health\\
Worcestershire Acute Hospitals NHS Trust\\

\vspace{2em}

In 2016, MBRRACE did not report the number of stillbirths or the number of neonatal deaths for the CoCH. The total number of births is given as 3,057 (the number of these that are multiple births is not given). A Freedom of Information request \citep{FOI_deaths} lists the number of neonatal deaths in 2016 as 8. Therefore, the death rate for 2016 for CoCH is estimated as $8/3057=0.2617\%$ which is equivalent to $2.617$ neonatal deaths per thousand births. Other death rates are given as a proportion of live births rather than of total births, so this rate may be slightly lower than the true rate (assuming 8 neonatal deaths) as the number of stillbirths for 2016 is not known.  However, the number of deaths reported in the FOI is slightly higher in some years than the MBRRACE data. If there were fewer than 8 deaths in 2016 according to the MBRRACE definition, then the rate of 2.617 would be slightly higher than the true rate.  

\section*{Appendix: edge probabilities for sensitivity analysis}

Table \ref{tab:edge_probs_sens} summarises the assumptions used for the sensitivity analysis. 

\begin{table}[ht]
\centering
\caption{Prior edge probabilities used to set distributions for the sensitivity analysis. The beta distribution was used for all parameters except the rate parameters $\tau$ and $\tau_{s}$ which were assigned lognormal distributions.}
\label{tab:edge_probs_sens}
\begin{tabular}{|l|c|c|}
\hline
Edge probability & Mean value & 5th percentile \\
\hline
$p(k)$                          & $1/10000$ & --- \\
$p(l|k)$                       & $1/100$   & --- \\
$p(s)$                       & $1/2$     & $1/4$ \\
$p(i|k,s)$                      & $1$       & ---\\
$\tau$   & $2$       & $1.33$ \\
$\tau_{s}$ & $2$ & $1.33$ \\
$p(m|k,s)$                    & $1$       & --- \\
$p(m|k,s^*)$                   & $1$       & --- \\
$p(m|k^*,s)$                & $1/5$     & $1/50$ \\
$p(m|k^*,s^*)$            & $1/10$    & $1/100$ \\
$p(d|k,l,m)$               & $1/10$    & $1/20$ \\
$p(d|k,l^*,m)$           & $1/10000$ & $1/30000$ \\
$p(d|k^*,m)$             & $1/10000$ & $1/30000$ \\
$p(n|k,l)$                  & $1$       & --- \\
$p(n|k^*,i)$              & $1/10$    & $1/100$ \\
\hline
\end{tabular}
\end{table}

\section*{Appendix: further sensitivity analysis}

\begin{figure}
    \centering
    \includegraphics[width=0.8\linewidth]{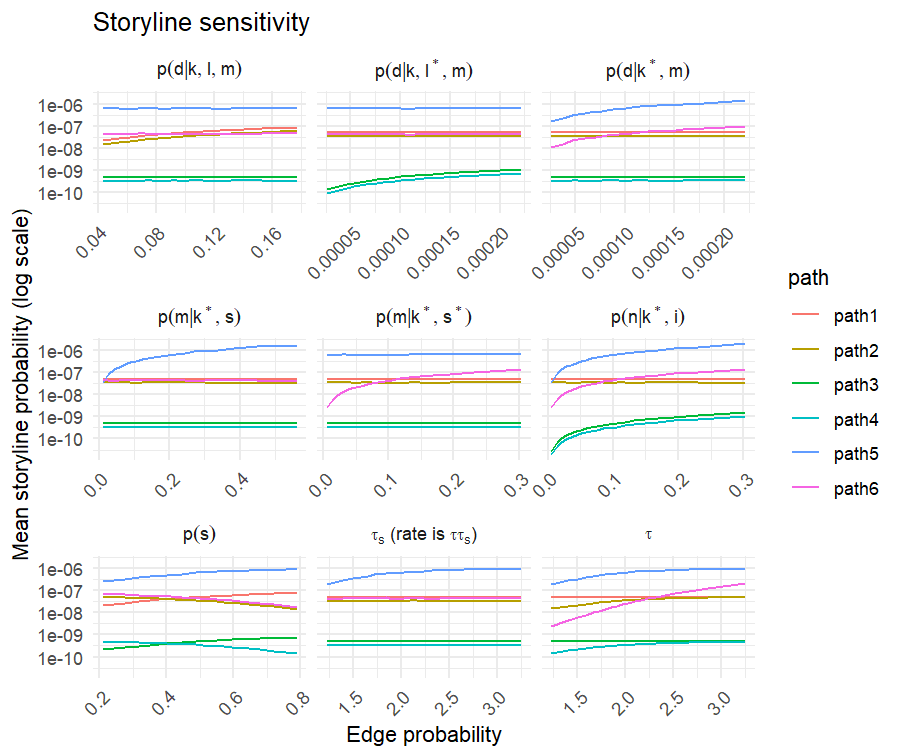}
    \caption{Mean storyline probability as edge probability varies, integrated over uncertainty in the remaining parameters.}
    \label{fig:sen_p}
\end{figure}

In Figure \ref{fig:sen_p} the sensitivity of the storyline probabilities against variation in the edge probabilities is checked. Interestingly, it is the storylines associated with the defence that are most variable (paths 3 to 6), and in particular path 5, which is the storyline modelling that there was no serial killer on an unsafe ward.  

\end{document}